\documentclass[10pt]{article}
 \usepackage{epsfig}
 \usepackage{amssymb,amsmath,amsthm,amscd}
\usepackage{latexsym}
\usepackage[dvipsnames]{xcolor}
\usepackage{graphicx}
\usepackage{float}
\usepackage[margin=0.93in]{geometry}
 \theoremstyle{plain}
 \newtheorem{thm}{Theorem}[section]
 \newtheorem{lemma}[thm]{Lemma}
  \newtheorem{rem}[thm]{Remark}
 
 \newtheorem{prop}[thm]{Proposition}
 \newtheorem{cor}[thm]{Corollary}
 \title{Highly charged ion channels: A Poisson-Nernst-Planck model study of flux suppression and selectivity}%Effects on ionic flows through membrane channels from large permanent charges via  Poisson-Nernst-Planck systems: A critical step towards the selectivity of cations}

\author{Jianing Chen\footnote{School of Mathematical Sciences, Zhejiang Normal University, Jinhua, Zhejiang 321004, China, E-mail: JianingChen@zjnu.edu.cn},\;  Hamid Mofidi\footnote{Beijing Institute of Mathematical Sciences and Applications (BIMSA), Beijing 101408, China ({\tt h.mofidi@bimsa.cn}).} \footnote{Yau Mathematical Sciences Center, Tsinghua University, Beijing 100084, China.},\;  
Jie Song\footnote{School of Mathematics and Statistics, Linyi University, Linyi, Shandong 276000, China, E-mail:  songjie@lyu.edu.cn}\; and Mingji Zhang\footnote{Department of Mathematics, New Mexico Institute of Mining and Technology, Socorro, NM 87801, USA, E-mail: mingji.zhang@nmt.edu.}  }
\date{\empty}

\begin{document}
 \maketitle

\begin{abstract}
We study a quasi-one-dimensional Poisson--Nernst--Planck model for ionic transport through a channel containing a large permanent charge distribution, a key structural feature of selective ion channels. The model includes three ion species, namely two cation species and one anion species, allowing us to investigate competition and selectivity among distinct cations. Using a geometric singular perturbation framework together with a regular expansion in the reciprocal of the permanent charge, we derive explicit formulas for the leading-order term and the first-order correction of each individual ionic flux. The results show that increasing permanent charge uniformly suppresses the fluxes of the cation species, whereas its effect on the anion flux may be either enhancing or reducing, depending on the boundary conditions and the channel geometry.
They further yield a quantitative characterization of selectivity between the two cation species. The results further identify explicit charge- and geometry-dependent transport laws in the large-charge regime and provide a rigorous framework for understanding flux suppression and cation selectivity in highly charged ion channels.
\end{abstract}

\noindent
{\bf Key Words.} PNP, permanent charge, channel geometry, individual flux,  selectivity

\noindent
{\bf AMS subject classification.} 34A26, 34B16, 34D15, 37D10, 92C35

\pagestyle{myheadings} \thispagestyle{plain} \markboth{Large permanent charge effects on ionic flows}{
 J. Chen, H. Mofidi, J. Song and M. Zhang}

\section{Introduction}
\setcounter{equation}{0}

Ion channels provide pathways for ionic transport across cell membranes, generating electric signals that enable intercellular communication and underpin many physiological functions. These channels are characterized by their permanent charge distribution and geometric structure, and they can be
conveniently viewed as nanoscale devices. The permanent charge in particular is a major structural factor that largely determines a channel’s function – for example, it influences the magnitudes of individual ionic fluxes and critically contributes to the channel’s selectivity for specific ions. In addition to the fixed charge, other parameters such as the transmembrane voltage and the ionic concentrations in the bathing solutions interact in a nonlinear fashion with the channel’s structure, together producing the rich transport properties observed in ion channels. Given the multi-scale nature and multiple coupled parameters in ionic flow, a sound mathematical model and analysis are essential for a comprehensive understanding of ion-channel behavior.

Poisson-Nernst-Planck (PNP) systems serve as a fundamental continuum model for ionic motion through channels (\cite{CE, E, E03, GE02, Hen, HLE, NR, RABI}). However, the multi-scale features and many parameters in PNP models pose great challenges for extracting concrete, biologically relevant properties via analysis. Experimentally, one can typically measure only macroscopic current-voltage (I-V) relations, whereas the detailed internal dynamics of ion permeation remain inaccessible (\cite{Eis11}). This limitation motivates theoretical approaches: generally, a fruitful strategy is to first study extreme parameter regimes in simplified settings to discern key robust phenomena. Indeed, mathematical analysis of PNP models has a long history (\cite{Bar,BCE, BJLLZ, DWZ, HFEL12, JEL,  LL, LWWYZ21, LWWYZ, PJ, SN, WHWH, ZGLL} and the references therein). Seminal studies applied steady-state PNP equations to narrow membrane channels and examined qualitative properties of ionic currents in tractable limits. These efforts laid the groundwork for more advanced
analyses aiming to bridge models and biological function. Two parameters have emerged as particularly important in governing ionic flows: (i) the dimensionless Debye length $\varepsilon$ (ratio of the electrostatic screening length to a characteristic length of the system), and (ii) the permanent charge
$Q$ (scaled to a reference concentration) which represents the fixed protein charge density in the channel. Typical ion-channel systems have a very small $\varepsilon$ (on the order of $10^{-3}$, see \cite{EL-17}). Exploiting this, a geometric singular perturbation approach (treating $\varepsilon$ as small) has been developed to analyze classical PNP models (see \cite{AEL, ELX14, Liu05, Liu09, LW, LX14} and the references therein). In such an approach, the full boundary-value problem can be rigorously reduced to a low-dimensional algebraic governing system, which retains the essential physical parameters and from which approximate solutions (singular orbits) can be constructed. The singular perturbation framework has also been extended to include steric (finite ion size) effects in PNP models (see \cite{BCZ, CZ22, JL, LLYZ} for example). Such extensions yield more accurate descriptions for moderately selective channels, for example by modeling competition between multiple cations in a crowded pore, but they do not fully resolve the issues presented by highly selective channels. In other words, idealized corrections for finite ion size can capture low-selectivity behavior, yet additional factors must be considered to understand high-selectivity ion channels. 

Among all factors, the permanent charge $Q$ carried by the channel protein is arguably the most crucial for selectivity and flow properties. Prior theoretical work on PNP models has mainly focused on cases of zero or small permanent charge (e.g. \cite{BWZ, CWZZ, JLZ15, Liu05, ML20, WBZ}), treating $Q$ as a perturbative parameter. In particular, for a channel with a small fixed charge, one can derive explicit analytic formulas for the I-V relation and individual ionic fluxes by regular perturbation analysis (\cite{BWZ, JLZ15, WBZ}). These analyses have shown that a tiny permanent charge can produce a variety of qualitative effects depending on the boundary conditions: for example, a small positive $Q$ may either enhance or reduce the fluxes of each ion species in several possible combinations, but it cannot enhance the cation’s flux while reducing the anion’s flux. Furthermore, the influence of a small charge is maximized when the charged region of the channel (often called the selectivity filter) is confined to a very short and narrow segment. This theoretical prediction is remarkably consistent with the structural design of real ion channels, which typically contain a short, narrow, highly charged filter region. Indeed, such a localized permanent charge can significantly modulate ionic fluxes, whereas a more spread-out or weaker charge has far less effect. These insights from the small-$Q$ regime have deepened our understanding of ion transport $-$ for instance, clarifying that a small positive charge cannot simultaneously facilitate cation flow and hinder anion flow, and highlighting why evolution might concentrate strong charges in a short pore segment to tune a channel’s selectivity. 
 The regime of large permanent charge is particularly relevant for highly selective channels, yet it has been much less understood analytically than the small-charge regime. A recent large-charge analysis in \cite{ZL} treated a simplified setting with one cation species and one anion species. That framework is informative for coion/counterion transport, but it does not address the central selectivity question of how a strongly charged channel discriminates between \emph{competing cation species}. In particular, a one-cation model cannot capture competition-induced selectivity between cations of the same valence.

In this work, we analyze a quasi-one-dimensional steady PNP model with two cation species and
one anion species in the presence of a large permanent charge. This multi-cation setting makes it
possible to study, within a rigorous asymptotic framework, how strong permanent charge reshapes
the individual fluxes and generates selective suppression among distinct cations.

 Starting from the geometric singular perturbation reduction developed in \cite{BWZ}, we perform a regular expansion in the small parameter $\nu = 1/|Q|$ and derive explicit formulas for the
leading-order term and first-order correction of each individual ionic flux in the large-charge
regime. These formulas turn the effect of permanent charge from a qualitative observation into a
quantitative transport law: they show exactly how the individual fluxes depend on the boundary
data, the transmembrane potential, and the geometry of the charged region.

This explicit asymptotic description allows us to prove monotonic suppression of cation fluxes
for large permanent charge, to identify the parameter regimes in which the anion flux is enhanced
or reduced, and to quantify selectivity between competing cation species.

In particular, we reveal the nonlinear coupling among different system parameters (channel charge, geometry, boundary conditions) in the large-$Q$ regime and how this coupling gives rise to distinct ionic flow dynamics that are invisible to conventional measurements. For instance, our analysis shows that when multiple
cations compete, a strongly charged channel can exhibit pronounced selectivity$-$favoring or disfavoring one cation species over another$-$even when those ions have the same valence. In essence, a high permanent charge amplifies competitive exclusion: it can preferentially attract a certain cation species
into the channel while effectively blocking or expelling others, depending on subtle differences in the ions’ conditions. Such selective conduction behavior, driven purely by charge$-$flux interactions, cannot be directly observed from macroscopic I-V curves alone. 
{ At the level of qualitative transport laws, the analysis yields three principal conclusions: large permanent charge suppresses cation fluxes, the response of the anion flux depends sensitively on the boundary data and channel geometry, and competition between cation species produces a quantifiable selectivity effect even for ions with the same valence. These conclusions are made precise in the asymptotic flux formulas of Section~\ref{ExpansionQ} and in the monotonicity and selectivity
results of Section~\ref{Eprop}.}

\subsection{Quasi-one-dimensional Poisson-Nernst-Planck models.} 
Based on the fact that ion channels have narrow cross-sections relative to their lengths, the following quasi-one-dimensional PNP system was first proposed in \cite{NE} and was justified rigorously in \cite{LW} for special cases. It reads
\begin{align}\begin{split}\label{PNP}
&\frac{1}{A(X)}\frac{d}{d X}\bigg(\varepsilon_r(X)\varepsilon_0A(X)\frac{d \Phi}
{d X}\bigg)=-e_0\bigg(\sum_{s=1}^nz_sC_s(X)+Q(X)\bigg),\\
&\frac{d\mathcal{ J}_k}{d X}=0, \quad -\mathcal{ J}_k=\frac{1}{k_B T}\mathcal{ D}_k(X)A(X)C_k(X)\frac{d\mu_k}{d X}, \quad
k=1,2,\cdots, n,
\end{split}
\end{align}
where $X\in[0, l]$ is the position variable along the longitudinal axis of an ion channel including two boundaries, $A(X)$ represents the cross sectional area of the channel over position $X$; $\varepsilon_r(X)$ is the relative dielectric coefficient, $\varepsilon_0(X)$ is the  local dielectric coefficient; $\Phi(X)$ is the electric potential, $Q(X)$ is the permanent charge density of the channel, $e_0$ is the elementary charge, $k_B$ is the Boltzmann constant, $T$ is the absolute temperature. For the $k$th ion species, $z_k$ is the ion valence,  $C_k(X)$ is the ion concentration,   ${\cal J}_k$  is the flux density,  ${\cal D}_k(X)$ is the diffusion coefficient, and $\mu_k(X)$ is the electrochemical potential.
 
Equipped with the system \eqref{PNP}, we impose the following boundary conditions (see \cite{EL} for a reasoning), for $k=1, 2, \cdots, n$,
\begin{equation}\label{BC}
\Phi(0)={\mathcal V}, \quad C_k(0)=\mathcal{L}_k>0; \quad \Phi(l)=0, \quad C_k(l)=\mathcal{R}_k>0.
\end{equation}

For the $k$th ion species, the term $\mu_k(X)$ in the system \eqref{PNP} represents the electrochemical potential, which 
consists of the ideal component $\mu_k^{id}(X)$ and the excess component $\mu_k^{ex}(X)$: $\mu_k(X)=\mu_k^{id}(X)+\mu_k^{ex}(X),$ where 
\begin{equation} \label{ideal}
\mu_k^{id}(X)=z_ke_0\Phi(X)+k_BT\ln\frac{C_k(X)}{C_0}
\end{equation}
and 
$\displaystyle{C_0=\max_{1\leq k \leq n} \big\lbrace \mathcal{L}_k, \mathcal{R}_k, \sup_{X\in[0, l]} |Q(X)| \big\rbrace}
$ is some characteristic number density. %\end{equation} 
The excess component $\mu_k^{ex}$ accounts for steric effects. The classical PNP model only includes the ideal component and ignores ion-to-ion interactions.

Permanent charge is the major structural quantity of an ion channel. It defines the ion channel and its interaction with boundary conditions plays the predominant role for ionic flow properties or functions of the ion channel.  The permanent charge $Q(x)$ in \eqref{PNP} is a mathematical model for ion channel structure assumed to be known thanks to the advances of cryo-electron microscopy recognized in the $2017$ Nobel Prize. In general, the permanent charge $Q(X)$ is modeled by a piecewise constant function, that is, we assume, for a partition $X_0=0<X_1<\cdots<X_{m-1}<X_m=l$ of $[0,l]$ into $m$ subintervals, $Q(X)=Q_j$ for $x\in(X_{j-1}, X_j)$ where $Q_j$'s are constants with $Q_1=Q_m=0$ (the intervals $[X_0, X_1]$ and $[X_{m-1}, X_m]$ are viewed as the reservoirs where there is no permanent charge).

%------------------

\subsection{Main contributions}
Our main contribution is a large-permanent-charge asymptotic theory for a quasi-one-dimensional PNP model with two cation species and one anion species. In contrast to earlier analyses that treated small permanent charge or only a single cation, we derive explicit leading-order and first-order formulas for the individual ionic fluxes in the regime of large permanent charge and use these formulas to identify qualitative transport laws that are specific to multi-cation competition. More precisely, our contributions are as follows.

\begin{itemize}
\item[(i)] \textbf{Explicit large-charge asymptotics for individual fluxes:}
By combining the geometric singular perturbation reduction with a regular expansion in the small parameter $\nu=1/Q$, we obtain analytic expressions for the leading-order term and the first correction of each individual flux; see Section~\ref{ExpansionQ}. In particular, the explicit leading-order and first-order expansions reveal how the individual ionic fluxes depend on the boundary concentrations, the transmembrane potential, the permanent charge, and the channel geometry; see Proposition~\ref{0th-term} and the formulas derived in Section~\ref{ExpansionQ}.

\item[(ii)] \textbf{Establishment of flux monotonicity and selectivity characterization:} The asymptotic formulas imply that increasing permanent charge suppresses the cation fluxes monotonically, whereas the effect on the anion flux depends in a nontrivial way on the boundary data and channel geometry. We establish the monotonicity of the individual ionic fluxes in the large-charge regime; see Theorems~\ref{J11}, \ref{J21}, and \ref{J31}. Furthermore, we derive a  quantitative characterization of selectivity between the two competing cation species and show that ion-channel selectivity is generated by sensitive nonlinear interactions among diffusion, boundary, and geometric parameters; see Theorem~\ref{PSC}.

\item[(iii)] \textbf{Verification and extension of prior research:}
We confirm and extend earlier results in the present large-permanent-charge, multi-cation setting. In particular, we broaden the scaling-law picture in \cite{ZL}; see Proposition~\ref{sca}, and show that the effect of permanent charge on selectivity is strongest when the charged region is localized in a short and narrow part of the channel; see Proposition~\ref{SN} and Remark~\ref{SDCG}.
\end{itemize}

%------------------------
\medskip

{We emphasize that the present study is carried out within the classical quasi-one-dimensional PNP framework and includes only the ideal electrochemical potential. Thus, the analysis does not account for steric effects, ion-ion correlations, or channel-specific molecular interactions. Its purpose is to isolate the roles of large permanent charge and channel geometry in a setting where explicit asymptotic formulas and rigorous qualitative conclusions can still be obtained.
Accordingly, the results identify a robust charge-driven mechanism for flux suppression and
selectivity, rather than a complete quantitative model for any particular biological channel.}

The rest of this paper is organized as follows. In Section \ref{Setups}, we set up our problems and briefly recall  some relevant results established in \cite{BWZ}, which is the starting point of our analysis.  In Section \ref{ExpansionQ}, we expand the singular orbit along the large permanent charge, and obtain the explicit expressions of the individual ionic fluxes.  In Section \ref{Eprop}, we focus on the qualitative properties of the individual ionic fluxes, and the selectivity between two cations.  A concluding remark is provided in Section \ref{rem}. Some proofs are provided in Appendix Section \ref{appendix}.

%%%%%%%%%%%%%%%%%%%%%%%%%%%%%%
%\medskip

\begin{figure}[H]
    \centering
    \includegraphics[width=0.85\textwidth]{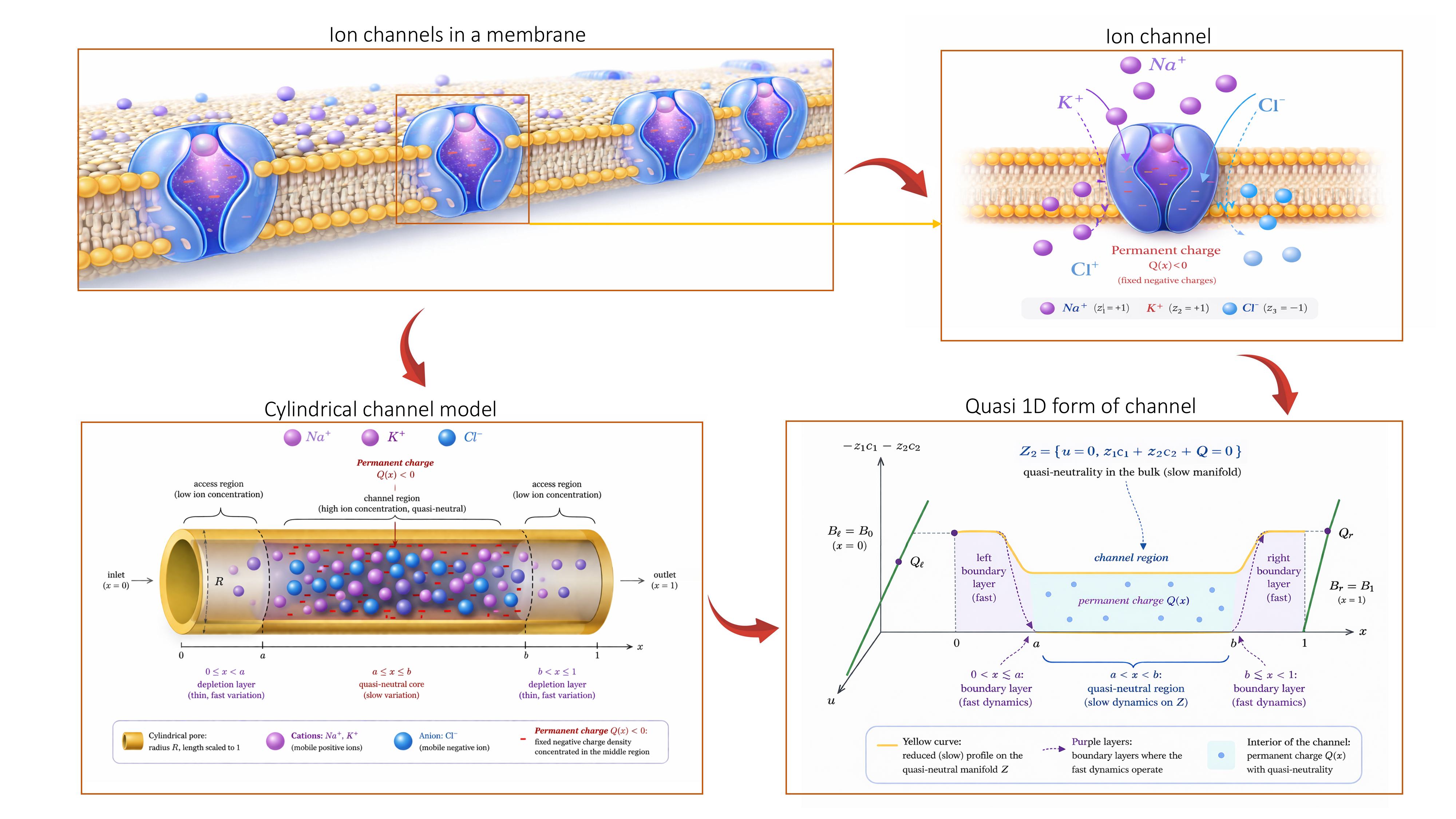}
    \caption{\em From biological channel to reduced model: a membrane containing ion channels is first idealized by a single channel with two cation species, one anion species, and a permanent charge distribution; this is then represented as a cylindrical pore and finally reduced to the quasi-one-dimensional Poisson--Nernst--Planck framework used in the analysis. The final panel emphasizes the boundary layers and quasi-neutral interior that underlie the geometric singular perturbation structure.}
    \label{fig:PNP_flowchart}
\end{figure}

%%%%%%%%%%%%%%%%%%%%%%%%%%%%%%
\section{Problem Setup and relevant results.}\label{Setups}
\setcounter{equation}{0}
%%%%%%%%%%%%%%%%%%%%%%%%%%%%%%
%%%%%%%%%%%%%%%%%%%%%%%%%%%%%%
\subsection{Assumptions and dimensionless rescaling of the PNP system}
The basic setting of this work is the same as  in \cite{BWZ}, except that here we assume  the permanent charge is large compared with boundary concentrations. To be specific, we assume
\begin{itemize}
\item[(A1)] The ionic mixture consists of  three ion species ($n=3$) with $z_1=z_2=-z_3=1$ (such as Na$^+$, K$^+$ and Cl$^-$).
\item[(A2)] The distribution of permanent charges is modeled by  
\begin{equation}\label{Q}
Q(X)=
    \begin{cases}
        0 & \text{if } X\in(X_0, X_1)\cup(X_2,X_3),\\
        Q_2 & \text{if } X\in(X_1,X_2),\\
    \end{cases}
\end{equation}
where $X_0=0$, $X_3=l$,  and $Q_2>0$ is a large constant compared with boundary concentrations;
\item[(A3)] For the electrochemical potential $\mu_i$, we only include  the ideal component $\mu_i^{id}$ given by \eqref{ideal}.
\item[(A4)]  The relative dielectric coefficient and the diffusion coefficient are constants,
that is, $\varepsilon_r(X)=\varepsilon_r$ and $D_i(X)=D_i$.
\end{itemize}
Under the assumptions (A1)-(A4), together with the following dimensionless rescaling
\begin{align*}
\begin{split}
&\varepsilon^2=\frac{\varepsilon_r\varepsilon_0 k_BT}{e_0^2l^2C_0},\ x=\frac{X}{l}, \ h(x)=\frac{A(X)}{l^2}, \ \mathcal{D}_i=lC_0D_i, \ J_i=\frac{\mathcal{J}_i}{D_i},\\
&\phi(x)=\frac{e_0}{k_BT}\Phi(X), \ V=\frac{e_0}{k_BT}\mathcal{V}, \ c_i(x)=\frac{C_i(X)}{C_0}, \ L_i=\frac{\mathcal{L}_i}{C_0}, \ R_i=\frac{\mathcal{R}_i}{C_0}.
\end{split}
\end{align*}

In terms of the new variables and upon introducing $u=\varepsilon\dot{\phi}$ and $\tau=x$, the system \eqref{PNP} is recast to 
\begin{align}\label{slow}
\begin{split}
\varepsilon\dot{\phi}=&u,\quad \varepsilon\dot{u}=-
c_1-c_2+c_3-Q(\tau)-\varepsilon\frac{h'(\tau)}{h(\tau)}u, \\
\varepsilon\dot{c}_k=&-uc_k-\varepsilon\frac{J_k}{h(\tau)},\quad \dot{J}_k=0,\quad \dot{\tau}=1,\quad k=1,2,3,
\end{split}
\end{align}
where the symbol dot denotes the derivative with respect to the $x$-variable. 

The boundary condition \eqref{BC} becomes, for $k=1,2,3$,
\begin{equation}\label{DLBC}
\phi(0)=V,\; c_k(0)=L_k>0; \quad \phi(1)=0,\; c_k(1)=R_k>0.
\end{equation}

Correspondingly, the permanent charge $Q(x)$ now reads, with $Q_2$ replaced by $Q_0$,
\begin{equation}\label{nQ}
Q(x)=
    \begin{cases}
        0 & \text{if } x\in(0,x_1)\cup(x_2,1),\\
        Q_0 & \text{if } x\in(x_1,x_2).
        %0 & \text{if } x_2<x<1.
    \end{cases}
\end{equation}

 We highlight the presence of two distinguished singular parameters in this problem: $\varepsilon$ and $Q_0$. Our primary objective is to derive an asymptotic expansion of the solution to the boundary value problem in  terms of small $\varepsilon$ and large $Q_0$. The order in which these two limiting processes are undertaken  is crucial.  The correct approach is to first take large $Q_0$, and then, for a fixed $Q_0$, examine the behavior as  $\varepsilon$ small. This is because the nature of the singular perturbation caused by $\varepsilon$ depends fundamentally on the magnitude of $Q_0$. To achieve this, we assume that the dimensionless parameter $|Q_0|$ is sufficiently large, while $\varepsilon$ is sufficiently small, ensuring the product $\varepsilon|Q_0|$ remains small. Under these conditions,  the boundary value problem can be analyzed within the framework of singular perturbation theory, treating $\varepsilon$ as a small perturbation. 
  
\subsection{A relevant result: governing system $F(A)=0$ for $n=3$}
We now briefly recall some relevant results established in \cite{BWZ}, which are the starting point of our work. For $n=3$ with $z_1=z_2>0>z_3$, the authors in \cite{BWZ} employed geometric singular perturbation theory to construct the singular orbit of the system \eqref{slow}-\eqref{DLBC}. The system is reduced to a connection problem: finding an orbit of \eqref{slow} from 
$B_L=\{(\phi, u, c_1,c_2,c_3, J_1, J_2, J_3,x): \phi=V, c_k=L_k, x=0 \}$ to
$B_R=\{(\phi, u, c_1,c_2,c_3, J_1, J_2, J_3,x): \phi=0, c_k=R_k, x=1\}.$

Due to the jumps of the permanent charge $Q(x)$ at $x=x_1$ and $x=x_2$, the construction of singular orbits is naturally split into three subintervals $[x_0, x_1],\ [x_1, x_2]$ and $[x_2,x_3]$ stated as follows. To do so, we will preassign some values of $(\phi, c_1, c_2, c_3)$ at $x=x_1$ and $x=x_2$: 
\begin{align}\label{UK}
\phi(x_j)=\phi^{[j]},\quad c_k(x_j)=c_k^{[j]}
\end{align}with given $\phi^{[0]}=V$ and $c_k^{[0]}=L_k$ at $x_0=0$, $\phi^{[3]}=0$ and $c_k^{[3]}=R_k$ at $x_3=1,$ and introduce the set, for $j=0,1,2,3,$
\[B_j=\left\{(\phi, u, c_1,c_2,c_3, J_1, J_2, J_3,x): \phi=\phi^{[j]}, c_1=c_1^{[j]}, c_2=c_2^{[j]}, c_3=c_3^{[j]}, x=x_j \right\}.\]
Notice that $B_0=B_L$ and $B_3=B_R.$ Over each subinterval, a singular orbit typically consists of two singular layers and one regular layer.% (see Figure 

\begin{itemize}
\item[(i)] On $[x_0, x_1]$, a singular orbit from $B_0$ to $B_1$ consists of two singular layers at $x=x_0=0$ and $x=x_1$, denoted by $\Gamma^{[0,r]}$ and $\Gamma^{[1,l]}$ and a regular layer $\Lambda_1$. Furthermore, with the preassigned values $(\phi^{[1]}, c_1^{[1]}, c_2^{[1]}, c_3^{[1]})$, the flux $J_k^{[1]}$ and  $u^{[1,l]}$ (see Proposition $2.3$ in \cite{BWZ}, also for $u^{[1,r]}, u^{[2,l]}$ and $u^{[2,r]}$ in the following discussion) are uniquely determined such that
\[\big(\phi^{[1]}, u^{[1,l]}, c_1^{[1]}, c_2^{[1]}, c_3^{[1]}, J_1^{[1]}, J_2^{[1]}, J_3^{[1]}, x_1\big)\in B_1.\]

\item[(ii)] On $[x_1, x_2]$, a singular orbit from $B_1$ to $B_2$ consists of two singular layers at $x=x_1$ and $x=x_2$, denoted by $\Gamma^{[1,r]}$ and $\Gamma^{[2,l]}$ and a regular layer $\Lambda_2$. Furthermore, with the preassigned values $(\phi^{[1]}, c_1^{[1]}, c_2^{[1]}, c_3^{[1]})$ and $(\phi^{[2]}, c_1^{[2]}, c_2^{[2]}, c_3^{[2]})$, the flux $J_k^{[2]}$, $u^{[1,r]}$ and $u^{[2,l]}$ are uniquely determined such that 
\[\big(\phi^{[1]}, u^{[1,r]}, c_1^{[1]}, c_2^{[1]}, c_3^{[1]}, J_1^{[2]}, J_2^{[2]}, J_3^{[2]}, x_1\big)\in B_1\] and \[\big(\phi^{[2]}, u^{[2,l]}, c_1^{[2]}, c_2^{[2]}, c_3^{[2]}, J^{[2]}, J_2^{[2]}, J_3^{[2]}, x_2\big)\in B_2.\]
\item[(iii)] On $[x_2, x_3]$, a singular orbit from $B_2$ to $B_3$ consists of two singular layers at $x=x_2$ and $x=x_3=1$, denoted by $\Gamma^{[2,r]}$ and $\Gamma^{[3,l]}$ and a regular layer $\Lambda_3$. Furthermore, with the preassigned values $(\phi^{[2]}, c_1^{[2]}, c_2^{[2]}, c_3^{[2]})$, the flux $J_k^{[3]}$ and  $u^{[2,r]}$ are uniquely determined such that
\[\big(\phi^{[2]}, u^{[2,r]}, c_1^{[2]}, c_2^{[2]}, c_3^{[2]}, J_1^{[3]}, J_2^{[3]}, J_3^{[3]}, x_2\big)\in B_3.\]
\end{itemize}

To get a singular orbit over the whole interval $[0,1]$, the following matching conditions are required
\begin{align}\label{MC}
J_k^{[1]}=J_k^{[2]}=J_k^{[3]}\ \mbox{for}\ k=1,2,3, u^{[1,l]}=u^{[1,r]}\ \mbox{and}\ u^{[2,l]}=u^{[2,r]}.
\end{align}
The number of matching conditions is eight, which is exactly the same number of unknowns that are preassigned in \eqref{UK}. The singular connection problem now is reduced to the governing system \eqref{MC} (see \cite{BWZ} for the explicit expression).

The detailed analysis in \cite{BWZ} is under electroneutrality boundary conditions 
\begin{align}\label{EN}
z_1L_1+z_2L_2+z_3L_3=z_1R_1+z_2R_2+z_3R_3=0,
\end{align}
which prevents sharp boundary layers that could cause nontrivial uncertainties in experiments.

We next recall some notation adopted in \cite{BWZ} for consistency, which will appear frequently in the following discussion. For $k=1,2,$ and $j=1,2,3,$
\begin{align}\label{Notation}
\begin{split}
&T^m=J_1+J_2+J_3,\quad T^c=J_1+J_2-J_3, \quad C^{[j-1,r]}=c_1^{[j-1,r]}+c_2^{[j-1,r]}, \\
& C^{[j,l]}=c_1^{[j,l]}+c_2^{[j,l]}, \quad C^{[k]}=c_1^{[k]}+c_2^{[k]}, \quad   L=L_1+L_2, \quad R=R_1+R_2,\\
&A=\sqrt{C^{[1]}c_3^{[1]}}, \quad B=\sqrt{C^{[2]}c_3^{[2]}},\quad Q_0=2Q,\quad \alpha=\frac{H(x_1)}{H(1)},\quad \beta=\frac{H(x_2)}{H(1)},
\end{split}
\end{align}where
$H(x)=\int_{0}^{x} \frac{1}{h(s)}ds.$
Note also that under  \eqref{EN},
$L=L_3$ and $R=R_3$. 

In \cite{BWZ}, under the further assumptions that $z_1=z_2=-z_3=1$ (such as Na$^+$, K$^+$ and Cl$^-$), $h(x)=1$ over the whole interval $[0,1]$,  and the electroneutrality condition \eqref{EN}, the governing system can be further reduced to a single equation $F(A)=0$  (see Section 2.2.1 in \cite{BWZ} for details). In current work, we take general $h(x)$, which represents the channel geometry. A similar argument to that in \cite{BWZ} gives 
\begin{align}\label{F(A)}
F(A)=e^{-T^my}\left(\sqrt{Q^2+A^2}+\frac{T^c}{T^m}Q \right)-\frac{T^c}{T^m}Q-\sqrt{Q^2+B^2},
\end{align}
where, with $\theta=\frac{\sqrt{Q^2+A^2}-Q}{\sqrt{Q^2+B^2}-Q}$, $B, y$ and $T^c$ are determined in terms of the variable $A$ by
\begin{align}\label{Fsyst1}
\begin{split}
B=&\frac{1-\beta}{\alpha}(L-A)+R, \quad T^m=2\frac{L-A}{H(x_1)},\\
T^c=&-\frac{2(L-A)}{H(x_1)\ln{\frac{BL}{AR}}}\bigg[\ln{\frac{BL}{AR}}-V-\ln{\frac{L}{R\theta}} -\frac{\sqrt{Q^2+B^2}-\sqrt{Q^2+A^2}}{Q}\\&
-\frac{(\beta-\alpha)(L-A)}{\alpha Q}\bigg],\\
T^cy=&-\frac{(\beta-\alpha)(L-A)}{\alpha Q}-\frac{\sqrt{Q^2+B^2}-\sqrt{Q^2+A^2}}{Q}.
\end{split}
\end{align}

For a given $Q$, the singular orbit can be constructed once a positive root $A$ of $F(A)=0$ is determined. Furthermore, the preassigned values $(\phi^{[1]},c_1^{[1]}, c_2^{[1]},c_3^{[1]})$ at $x=a$ and $(\phi^{[2]},c_1^{[2]}, c_2^{[2]},c_3^{[2]})$ at $x=b$ are given by
\begin{align}\label{Fsyst2}
\begin{split}
&c_1^{[1]}=\frac{LRe^{\delta_2}\left(\frac{R_1}{R}-\frac{L_1}{L}\right)+ L_1Be^{T^cy}\theta-R_1Ae^{\delta_1+\delta_2}}{ LBe^{T^cy}\theta-RAe^{\delta_1+\delta_2}}C^{[1]},\\
&c_2^{[1]}=\frac{-LRe^{\delta_2}\left(\frac{R_1}{R}-\frac{L_1}{L}\right)+L_2Be^{T^cy}\theta-R_2Ae^{\delta_1+\delta_2}}{LBe^{T^cy}\theta-RAe^{\delta_1+\delta_2}}C^{[1]},\quad c_3^{[1]}=\frac{A^2}{C^{[1]}},\\
&c_1^{[2]}=\frac{LRe^{\delta_2}\left(\frac{R_1}{R}-\frac{L_1}{L}\right)+L_1B-\frac{1}{e^{T^cy}\theta}R_1Ae^{\delta_1+\delta_2}}{LB-\frac{1}{e^{T^cy}\theta}RAe^{\delta_1+\delta_2}}C^{[2]},\\
&c_2^{[2]}=\frac{-LRe^{\delta_2}\left(\frac{R_1}{R}-\frac{L_1}{L}\right)+L_2B-\frac{1}{e^{T^cy}\theta}R_2Ae^{\delta_1+\delta_2}}{LB-\frac{1}{e^{T^cy}\theta}RAe^{\delta_1+\delta_2}}C^{[2]}, \quad c_3^{[2]}=\frac{B^2}{C^{[2]}},\\
&\phi^{[2]}=\frac{\ln{B}-\ln{R}}{\ln{(BL)}-\ln{(AR)}}\bigg[V+\ln\frac{L}{R\theta}+\frac{\sqrt{Q^2+B^2}-\sqrt{Q^2+A^2}}{Q}\\
& \qquad +\frac{(\beta-\alpha)(L-A)}{\alpha Q}\bigg]+\ln{\frac{R}{\sqrt{Q^2+B^2}-Q}}-\frac{\sqrt{Q^2+B^2}-B}{Q},\\
& \phi^{[1]}=\phi^{[2]}+\frac{(L-R)\alpha-(L-A)}{Q\alpha},
\end{split}
\end{align}
where
\begin{align}\label{Fsyst3}
\begin{split}
&C^{[1]}=\big(\sqrt{Q^2+A^2}-Q\big)e^{\frac{\sqrt{Q^2+A^2}-A}{Q}}, \quad C^{[2]}=\big(\sqrt{Q^2+B^2}-Q\big)e^{\frac{\sqrt{Q^2+B^2}-B}{Q}},\\
&\delta_1=\phi^{[1]}-V+\frac{1}{2}\ln{\frac{L_3}{L}}-\frac{1}{2}\ln{\frac{c_3^{[1]}}{C^{[1]}}}, \quad \delta_2=-\phi^{[2]}-\frac{1}{2}\ln{\frac{R_3}{R}}+\frac{1}{2}\ln{\frac{c_3^{[2]}}{C^{[2]}}}.
\end{split}
\end{align}
With careful calculation, we will show in next section that, for $\nu=1/Q>0$ small, there is a smooth function $A(\nu)=A_0+A_1\nu+O(\nu^2)$ such that $F(A)=0$. Then the expansions for the singular orbit can be derived directly.
%%%%%%%%%%%%%%%%%%%%%%%%%%%%%%%%%%%
%%%%%%%%%%%%%%%%%%%%%%%%%%%%%%%%%%%
\section{Expansions of singular orbits in large $Q$.}\label{ExpansionQ}
\setcounter{equation}{0}
%%%%%%%%%%%%%%%%%%%%%%%%%%%%%%%%%%%
%%%%%%%%%%%%%%%%%%%%%%%%%%%%%%%%%%%
Since the nonzero permanent charge $Q$ is large, its reciprocal $1/Q$ is a small parameter. Therefore, we can further regard the problem as a regular perturbation in terms of $\nu$ defined by $\nu=1/Q$. In current work, we assume $Q>0$ so that $\nu>0$. The case with $Q<0$ can be discussed in a similar way. Considering the function $F$ in \eqref{F(A)} as a function of $A$ and $\nu$, one has
\begin{equation}\label{Fnu}
F(A,\nu)=\frac{1}{\nu}e^{-T^my}\Big(\sqrt{1+\nu^2A^2}+\frac{T^c}{T^m}\Big)-\frac{1}{\nu}\Big(\sqrt{1+\nu^2B^2}+\frac{T^c}{T^m}\Big),
\end{equation}
where the quantities in \eqref{Fsyst1} are now converted into
\begin{align}\label{Fsystnu}
\begin{split}
&B=\frac{1-\beta}{\alpha}(L-A)+R, \ T^cy=\frac{\alpha-\beta}{\alpha}(L-A)\nu-\sqrt{1+B^2\nu^2}+\sqrt{1+A^2\nu^2},\\
&T^c=-\frac{2(L-A)}{H(x_1)\ln{\frac{AL}{BR}}}\bigg[\ln{\frac{B}{A}}-V-\ln{\frac{\sqrt{1+\nu^2B^2}-1}{\sqrt{1+\nu^2A^2}-1}} -\sqrt{1+B^2\nu^2}\\&\qquad
+\sqrt{1+A^2\nu^2}-\frac{\beta-\alpha}{\alpha}(L-A)\nu \bigg],\quad T^m=2\frac{L-A}{H(x_1)}.
\end{split}
\end{align}
With $\nu$ small, we seek for the solution of $F(A,\nu)=0$ of the following form
\begin{align}\label{Expansion}
\begin{split}
&A(\nu)=A_0+A_1\nu+O(\nu^2), \quad B(\nu)=B_0+B_1\nu+O(\nu^2),\\
&J_k(\nu)=J_{k0}+J_{k1}\nu+O(\nu^2),\ k=1,2,3,  \quad y(\nu)=y_0+y_1\nu+O(\nu^2),
\end{split}\end{align} and  
these expansions will allow us to examine the effects on the fluxes $J_k(\nu)$ from small $\nu>0$. Note that in our expansions, although we only focus on $J_k(\nu)$ up to the first order, the higher order term $y_2\nu^2$ for $y(\nu)$ is needed (see Proposition \ref{F-G}).
 Correspondingly, one has
\begin{align}\label{Exp-2}
T^m=T_0^m+\nu T_1^m+O(\nu^2),\quad T^c=T_0^c+\nu T_1^c+O(\nu^2),
\end{align}where
$T_k^m=J_{1k}+J_{2k}+J_{3k}$ and $T_k^c=J_{1k}+J_{2k}-J_{3k},\ k=1,2$.
For convenience, we further introduce $\omega_1=\omega_1(L,R;\alpha,\beta),\ \omega_2=\omega_2(L,R, V;\alpha,\beta),\ \omega_3=\omega_3(L,R,V)$ and $\omega_4=\omega_4(L,R,V)$ given by 
\begin{align}\begin{split}\label{omega}
\omega_1=&(1-\beta)L+\alpha R,\quad \omega_2=(1-\beta)\sqrt{e^V L}+\alpha \sqrt{R},\quad
 \omega_3=\sqrt{e^{-V}L}-\sqrt{R},\\
 \omega_4=&V-\ln L+\ln R.
 \end{split}\end{align}

\subsection{Zeroth order terms in $\nu$.}\label{0th}
In Appendix \ref{A1A}, we prove that if $A=L$ (so that $T^m=0$ from \eqref{Fsystnu}), then for a given $(Q, L_k, R_k)$, there is a unique $V$ such that $T^m=0$. Therefore, $A=L$ does not provide a singular orbit in general. Similarly, for a given $(V, L_k, R_k)$, there is at most one $Q$ such that $T^c=0$. Therefore, in general, $T^c\neq0.$ Since we are focusing on the case with large $Q$, in the following discussion, we will always assume that $T^m\neq0$ and $T^c\neq 0$. Our main focus in this section is the zeroth order terms in $\nu$, more specifically, $A_0$ and $B_0$, which are established in the following result.
\begin{prop}\label{0th-term}
The function $F(A,\nu)$ can be extended continuously to $\nu=0$ by 
\begin{equation}\label{F(A,0)}
F(A, 0)=\frac{\beta-\alpha}{\alpha}(L-A)\frac{V+\ln{\frac{L}{R}}-2\ln{\frac{A}{B}}}{V+\ln{B}-\ln{A}}.
\end{equation}
$F(A,0)=0$ has a unique solution $A=A_0$ (and $B=B_0$)  given by
\begin{equation}\label{A0}
A_0=\frac{\sqrt{e^VL}\omega_1}{\omega_2},\quad B_0=\frac{\sqrt{R}\omega_1}{\omega_2}.
\end{equation}
Correspondingly, 
\begin{equation}\label{B0}
\begin{split}
y_0=0, \ y_1=\frac{\beta-\alpha}{2}H(1),\ J_{10}=J_{20}=0, \ J_{30}=\frac{2\sqrt{LRe^V}\omega_3}{H(1)\omega_2}.
\end{split}
\end{equation}
In particular, $J_{10}=J_{20}=0$ implies that large permanent charge plays an inhibited role in the fluxes of both cations.
\end{prop}
\begin{proof}
For the last two equations in \eqref{Fsystnu}, via the expansions of $\sqrt{1+x}$ and $\ln{(1+x)}$, one has 
\begin{align}\label{-T^c}
\begin{split}
T^c=&-\frac{2(L-A)}{H(x_1)\ln{\frac{BL}{AR}}}\bigg[\ln{\frac{B}{A}}-V-\frac{\beta-\alpha}{\alpha}(L-A)\nu
-\frac{B^2-A^2}{4}\nu^2
+O(\nu^4)\bigg],\\
T^cy=&-\frac{\beta-\alpha}{\alpha}(L-A)\nu-\frac{B^2-A^2}{2}\nu^2+O(\nu^4).
\end{split}
\end{align}
This gives $y=Y_1(A)\nu+O(\nu^2)$, where
\begin{equation}\label{y1}
Y_1(A)=\frac{\beta-\alpha}{2}\frac{H(1)(\ln BL-\ln AR)}{\ln{A}-\ln{B}-V}.
\end{equation}
Note that $y_0=0$.
Then
\begin{align} \label{Fnu1}
\begin{split}
F(A,\nu)&=\frac{1}{\nu}\left(1-T^mY_1(A)\nu+O(\nu^2)\right)\left(1+\frac{T^c}{T^m}+\frac{1}{2}A^2\nu^2+O(\nu^4)\right)\\
&\quad -\frac{1}{\nu}\left(1+\frac{T^c}{T^m}+\frac{1}{2}B^2\nu^2+O(\nu^4)\right)\\
&=\left(-T^m-T^c\right)Y_1(A)+O(\nu).
\end{split}
\end{align}
Substituting $T^m$ in \eqref{Fsystnu} and $T^c$ in \eqref{-T^c} to have 
\begin{align} \label{Fnu2}
\begin{split}
F(A,\nu)=\frac{\beta-\alpha}{\alpha}(L-A)\frac{V+\ln{\frac{L}{R}}-2\ln{\frac{A}{B}}}{V+\ln{B}-\ln{A}}+O(\nu).
\end{split}
\end{align}
Formula for $F(A,0)$ in \eqref{F(A,0)} follows thereafter.

Furthermore, $A=A_0$ is the solution for $F(A,0)=0$ if and only if $V+\ln{\frac{L}{R}}-2\ln{\frac{A_0}{B_0}}=0.$ Together with $B_0=(1-\beta)(L-A_0)/\alpha+R$, the expressions of $A_0$  and $B_0$ follow directly. The formula for $y_1$ then can be derived from \eqref{y1}.

From \eqref{Fsystnu} and \eqref{-T^c}, one has $-T_0^c=T_0^m=\frac{2(L-A_0)}{H(x_1)}$, which implies $J_{10}+J_{20}=0$. $J_{30}$ can  then be solved in terms of $A_0$. Note that $J_{10}=-J_{20}=\frac{1}{2}(J_{10}-J_{20}).$ 

We now derive the expression of $J_{10}-J_{20}$. From $(2.21)$ in \cite{BWZ}, one has
\begin{align*}
\begin{split}
J_1-J_2=\frac{L-A}{H(x_1)}\cdot \frac{V+\phi^{[2]}-\phi^{[1]}+\ln{\frac{L}{R}}+\ln{\frac{C^{[2]}}{C^{[1]}}}}{\ln{\frac{BL}{AR}}}\cdot \frac{L_1-L_2-\frac{c_1^{[1]}-c_2^{[1]}}{C^{[1]}}Ae^{\delta_1}}{L-Ae^{\delta_1}}.
\end{split}
\end{align*}
Substituting the formulas for $\phi^{[1]}, \phi^{[2]}, c_1^{[1]}, c_2^{[1]}$ in \eqref{Fsyst2} and those for $C^{[1]}$ and $C^{[2]}$ in \eqref{Fsyst3}, one has
\begin{align}\label{J1-J2}
\begin{split}
&J_1-J_2=\frac{L-A}{H(x_1)\ln{\frac{BL}{AR}}}\bigg(V+\frac{L(1-\alpha)+R\alpha-A}{Q\alpha}+\ln{\frac{L}{R}}-\ln\theta\\
&\quad+\frac{\sqrt{Q^2+B^2}-B}{Q}-\frac{\sqrt{Q^2+A^2}-A}{Q}\bigg)\bigg(\frac{L_1-L_2}{L-Ae^{\delta_1}}-\frac{Ae^{\delta_1}}{L-Ae^{\delta_1}}\\
&\quad\times\frac{2e^{\delta_2}(LR_1-L_1R)+(L_1-L_2)Be^{T^cy}\theta-(R_1-R_2)Ae^{\delta_1+\delta_2}}{LBe^{T^cy}\theta-RAe^{\delta_1+\delta_2}}\bigg).
\end{split}
\end{align}
Using the expression of $-T^cy$ in \eqref{Fsyst1}, $\delta_1$ and $\delta_2$ in \eqref{Fsyst3} and further expanding $J_1-J_2$ in terms of $\nu$, one has
\begin{align*}
\begin{split}
J_{10}-J_{20}=&\frac{L-A_0}{LH(x_1)\ln{\frac{B_0L}{A_0R}}}\bigg\{L_1-L_2-\frac{B_0L}{A_0^2(L-e^{-V}R)}\Big[\frac{2B_0(LR_1-L_1R)}{R}
\\
&+\frac{A_0^2}{B_0}\Big(L_1-L_2-(R_1-R_2)e^{-V}\Big)\Big]\bigg\}.
\end{split}
\end{align*}
With the expressions of $A_0$ and $B_0$, one has
\begin{align*}
\begin{split}
J_{10}-J_{20}=&-\frac{2\sqrt{LRe^V}w_3}{LH(1)(Le^V-R)\omega_2\omega_4}\Big((L_1-L_2)(Le^V-R)-2(LR_1-L_1R)\\&
-L(L_1-L_2)e^V+L(R_1-R_2)\Big).
\end{split}
\end{align*}
Recall that $L=L_1+L_2$ and $R=R_1+R_2$. It is easy to check that  
\[(L_1-L_2)(Le^V-R)-2(LR_1-L_1R)-L(L_1-L_2)e^V+L(R_1-R_2)=0.\] Therefore, $J_{10}-J_{20}=0$. Together with  $J_{10}+J_{20}=0$, one has $J_{10}=J_{20}=0$. 
\end{proof}

\subsection{First order terms in $\nu$.}\label{1st}
We now claim that, for $\nu$ near zero, $F(A, \nu)=0$ has a unique smooth solution $A=A(\nu)$ with $A(0)=A_0$, from which the first order terms in \eqref{Expansion} can be derived. For convenience, we introduce $ P_1=P_1(L,R,V;\alpha,\beta)$ and $P_2=P_2(L_1,L_2,R_1, R_2,V; \alpha,\beta)$  in our following discussion, which are given by 
\begin{align}\begin{split}\label{P1P2}
P_1=&\frac{(e^VL-R)\omega_1^2}{4H(1)(\beta-\alpha)\omega_2^2},\\
P_2=&-\frac{\omega_1^2\big[(L_1-L_2)(e^VL-R)+2(L_1R_2-L_2R_1)\big]}{4(\beta-\alpha)\omega_2\omega_3L\sqrt{LRe^V}} \left(\omega_4+2\ln{\frac{B_0}{R}}\right).
\end{split}\end{align}

\begin{prop}\label{F-G}
There exists $\nu_0>0$, such that $F(A, \nu)=0$ has a unique smooth solution $A(\nu)=A_0+A_1\nu+O(\nu^2)$ for $\nu \in [0, \nu_0)$ where
\begin{align}\label{A1}
\begin{split}
A_1=&\frac{\alpha(\beta-\alpha)e^VLR\omega_1\omega_3}{2\omega_2^3}+\frac{\alpha (e^VL-R)\omega_1^3\omega_4}{8(\beta-\alpha)\omega_2^3\omega_3}.
\end{split}
\end{align} Furthermore, 
\begin{align}\label{B1}
\begin{split}
&B_1=-\frac{1-\beta}{\alpha}A_1,\
J_{11}=P_1-\frac{\alpha\sqrt{LRe^V}\omega_3P_2}{\omega_2\omega_4H(x_1)},\ J_{21}=P_1+\frac{\alpha\sqrt{LRe^V} \omega_3P_2}{\omega_2\omega_4H(x_1)},\\
&J_{31}=-\frac{(\beta-\alpha)e^VLR\omega_1\omega_3}{H(1)\omega_2^3}-\frac{(e^VL-R)\omega_4\omega_1^3}{4(\beta-\alpha)H(1)\omega_3\omega_2^3} -\frac{e^VL-R}{2(\beta-\alpha)H(1)}\left( \frac{\omega_1}{\omega_2}\right)^2,\\
&y_2=0. 
\end{split}
\end{align}
\end{prop}
\begin{proof}
We defer the proof to the appendix Section \ref{appendix}.
\end{proof}

%---------------------

\medskip

\begin{figure}[H]
    \centering
    \includegraphics[width=0.6\textwidth]{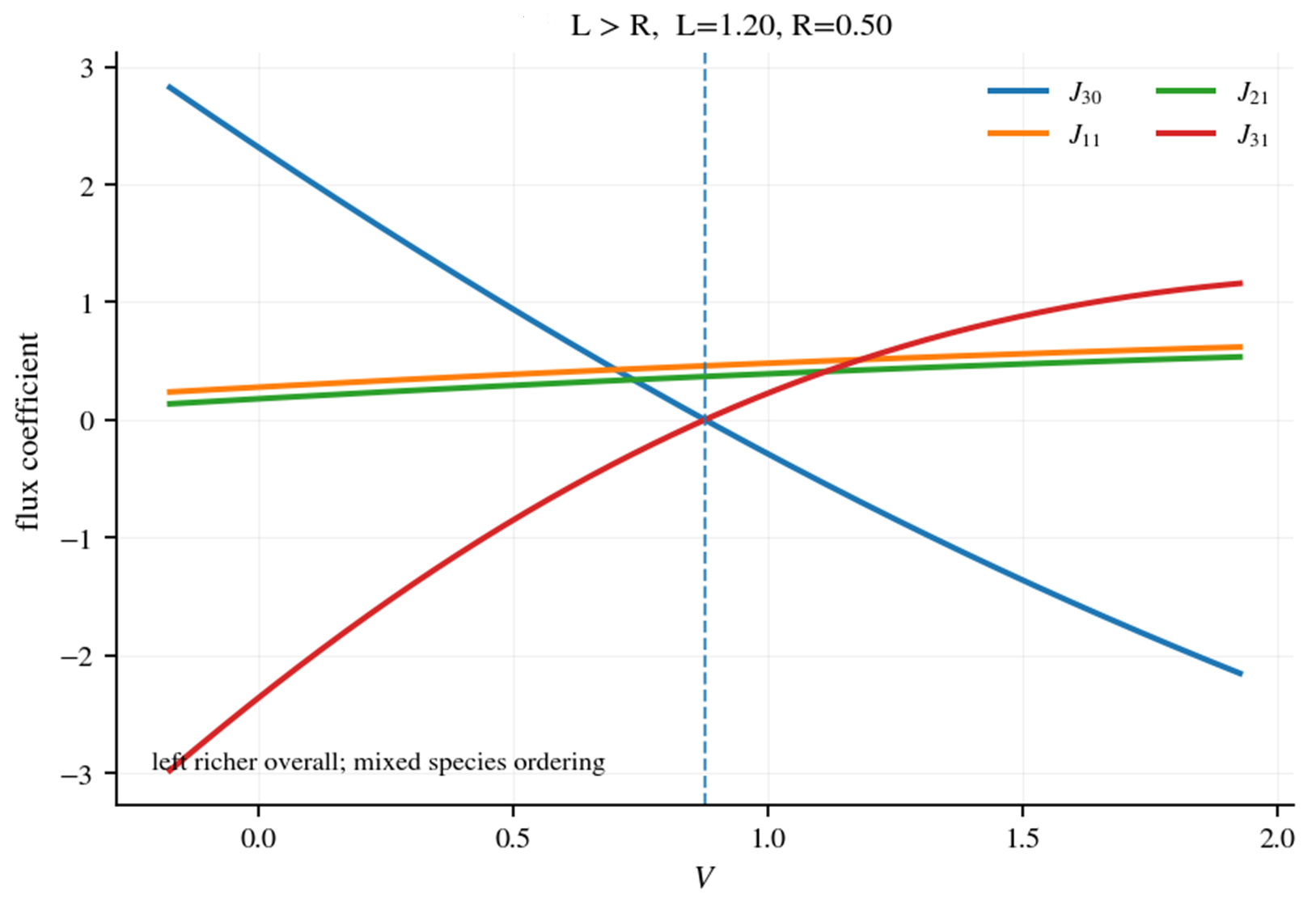}
    \caption{\em Flux coefficients from Eqs.~\eqref{B0} and \eqref{B1} under four representative boundary scenarios. The blue curve shows the leading anion term $J_{30}(V)$, while the orange, green, and red curves show the first-order coefficients $J_{11}(V)$, $J_{21}(V)$, and $J_{31}(V)$, respectively. In each panel, the dashed vertical line marks $V=\ln(L/R)$. Since $J_{10}(V)=J_{20}(V)=0$ in the large-permanent-charge regime, the first-order coefficients $J_{11}(V)$ and $J_{21}(V)$ determine the leading cation-specific flux behavior. The plot also shows that these asymptotic coefficients depend sensitively on the boundary scenario, while $J_{30}(V)$ changes sign at $V=\ln(L/R)$.
    }
    \label{fig:flux-panels}
\end{figure}

To illustrate the asymptotic flux structure derived above, we plot the coefficients
$J_{30}(V)$, $J_{11}(V)$, $J_{21}(V)$, and $J_{31}(V)$ under four representative
boundary scenarios in Figure~\ref{fig:flux-panels}. The figure is intended as an overview
of the large-permanent-charge expansion: since $J_{10}(V)=J_{20}(V)=0$, the cation-specific
behavior first appears through the coefficients $J_{11}(V)$ and $J_{21}(V)$, whereas the
leading anion coefficient $J_{30}(V)$ changes sign at $V=\ln(L/R)$. The plots also show
that the first-order coefficients depend sensitively on the boundary data and may exhibit
qualitatively different behaviors under different boundary scenarios. This figure will serve
as a visual reference for the qualitative analysis in Section~\ref{Eprop}.

\bigskip

%----------------

\medskip

The expansions of the quantities $(\phi^{[1]},c_1^{[1]}, c_2^{[1]},c_3^{[1]})$ at $x=x_1$ and $(\phi^{[2]},c_1^{[2]}, c_2^{[2]},c_3^{[2]})$ at $x=x_2$ can be obtained by a similar argument as that in Proposition \ref{F-G}. 
\begin{cor}
One has
\begin{align*}
\begin{split}
&c_1^{[1]}=\frac{N_{10}^{[1]}}{D_{0}^{[1]}}\nu+\frac{N_{11}^{[1]}D_{0}^{[1]}-N_{10}^{[1]}D_{1}^{[1]}}{(D_{0}^{[1]})^2}\nu^2+O(\nu^3), \\
&c_2^{[1]}=\frac{N_{20}^{[1]}}{D_{0}^{[1]}}\nu+\frac{N_{21}^{[1]}D_{0}^{[1]}-N_{20}^{[1]}D_{1}^{[1]}}{(D_{0}^{[1]})^2}\nu^2+O(\nu^3), \quad c_3^{[1]}=\frac{2}{e\nu}+\frac{2}{e}A_0+O(\nu),\\
&c_1^{[2]}=\frac{N_{10}^{[2]}}{D_{0}^{[2]}}\nu+\frac{N_{11}^{[2]}D_{0}^{[2]}-N_{10}^{[2]}D_{1}^{[2]}}{(D_{0}^{[2]})^2}\nu^2+O(\nu^3), \\
&c_2^{[2]}=\frac{N_{20}^{[2]}}{D_{0}^{[2]}}\nu+\frac{N_{21}^{[2]}D_{0}^{[2]}-N_{20}^{[2]}D_{1}^{[2]}}{(D_{0}^{[2]})^2}\nu^2+O(\nu^3), \quad c_3^{[2]}=\frac{2}{e\nu}+\frac{2}{e}B_0+O(\nu),\\
&\phi^{[1]}=-\ln{\nu}+\phi_0^{[1]}+\phi_1^{[1]}\nu+O(\nu^2),\quad \phi^{[2]}=-\ln{\nu}+\phi_0^{[2]}+\phi_1^{[2]}\nu+O(\nu^2).
\end{split}
\end{align*}
where
\begin{align*}
N_{10}^{[1]}=&\frac{e}{2}A_0^2\mathcal{K}_4,\ N_{20}^{[1]}=\frac{e}{2}A_0^2\mathcal{K}_5,\ N_{10}^{[2]}=\frac{e}{2}B_0^2\mathcal{K}_6,\ N_{20}^{[2]}=\frac{e}{2}B_0^2\mathcal{K}_7,\\
N_{11}^{[1]}=&\frac{e}{2}A_0^2\bigg[\mathcal{K}_1
 +2\frac{A_0^2}{B_0}\Big(\frac{A_1}{A_0}-\frac{B_1}{B_0}\Big)L_1+\frac{A_0^2}{B_0^2}B_1L_1-\frac{A_0^2}{B_0}L_1(L-A_0)\frac{\beta-\alpha}{\alpha}\\
&-\frac{A_0^2R_1}{B_0e^V}\mathcal{K}_3-\frac{A_0A_1R_1}{B_0e^V}\bigg] -\frac{eA_0}{2}(A_0^2-2A_1)\mathcal{K}_4,\\
N_{21}^{[1]}=&\frac{e}{2}A_0^2\bigg[-\mathcal{K}_1+2\frac{A_0^2}{B_0}\Big(\frac{A_1}{A_0}-\frac{B_1}{B_0}\Big)L_2+\frac{A_0^2}{B_0^2}B_1L_2-\frac{A_0^2}{B_0}L_2(L-A_0)\frac{\beta-\alpha}{\alpha}\\&
-\frac{A_0^2R_2}{B_0e^V}\mathcal{K}_3-\frac{A_0A_1R_2}{B_0e^V}\bigg] -\frac{eA_0}{2}(A_0^2-2A_1)\mathcal{K}_5,\\
D_{0}^{[1]}=&\frac{A_0^2}{B_0}\left(L-Re^{-V}\right),\ D_{0}^{[2]}=B_0\left(L-Re^{-V}\right),\\
D_{1}^{[1]}=&2\frac{A_0^2}{B_0}\Big(\frac{A_1}{A_0}-\frac{B_1}{B_0}\Big)L+\frac{A_0^2}{B_0^2}B_1L-\frac{\beta-\alpha}{\alpha}\frac{A_0^2}{B_0}L(L-A_0)-\frac{A_0}{B_0e^V}A_1R -\frac{A_0^2R}{B_0e^V}\mathcal{K}_3,\\
N_{11}^{[2]}=&\frac{e}{2}B_0^2\bigg[\mathcal{K}_1 +2\frac{B_0R_1}{e^V}\Big(\frac{A_1}{A_0}-\frac{B_1}{B_0}\Big)+B_1L_1-\frac{B_0R_1}{e^V}\mathcal{K}_2-\frac{A_1B_0R_1}{A_0e^V}\bigg]\\
&  -\frac{eB_0}{2}(B_0^2-2B_1)\mathcal{K}_6,\\
N_{21}^{[2]}=&\frac{e}{2}B_0^2\bigg[-\mathcal{K}_1+2\frac{B_0R_2}{e^V}\Big(\frac{A_1}{A_0}-\frac{B_1}{B_0}\Big)+B_1L_2-\frac{B_0R_2}{e^V}\mathcal{K}_2-\frac{B_0A_1R_2}{A_0e^V}\bigg]\\
&  -\frac{eB_0}{2}(B_0^2-2B_1)\mathcal{K}_7,\\
D_{1}^{[2]}=&2\Big(\frac{A_1}{A_0}-\frac{B_1}{B_0}\Big)\frac{B_0R}{e^V}+B_1L-\frac{B_0}{A_0e^V}A_1R -\frac{B_0R}{e^V}\mathcal{K}_2,\\
\phi_0^{[1]}=&\phi_0^{[2]}=\ln{\frac{2}{e}}-2\ln{\frac{\omega_1}{\omega_2}},\\
\end{align*}
\begin{align*}
\phi_1^{[1]}=&\frac{2\ln{\frac{B_0}{R}}}{\ln{\frac{L}{R}}-V}\bigg[2\Big(\frac{B_1}{B_0}-\frac{A_1}{A_0}\Big)+\frac{\beta-\alpha}{\alpha}(L-A_0)\bigg]-2\frac{B_1}{B_0}-\frac{\beta}{\alpha}(L-A_0)+L,\\
\phi_1^{[2]}=&\frac{2\ln{\frac{B_0}{R}}}{\ln{\frac{L}{R}}-V}\bigg[2\Big(\frac{B_1}{B_0}-\frac{A_1}{A_0}\Big)+\frac{\beta-\alpha}{\alpha}(L-A_0)\bigg]-2\frac{B_1}{B_0}+B_0.
\end{align*}
Here
\begin{align*}
\mathcal{K}_1=&LB_0\bigg(\frac{R_1}{R}-\frac{L_1}{L}\bigg)\bigg[\frac{B_1}{B_0}-\frac{2\ln{\frac{B_0}{R}}}{\ln{\frac{B_0L}{A_0R}}}\left(\frac{B_1}{B_0}-\frac{A_1}{A_0}+\frac{(\beta-\alpha)(L-A_0)}{2\alpha}\right)\bigg],\\
\mathcal{K}_2=&\frac{L(\beta-1)-R\alpha+(\alpha-\beta+1)A_0}{\alpha}+\frac{A_1}{A_0}-\frac{B_1}{B_0}+B_0-A_0,\\
\mathcal{K}_3=&\frac{L(\alpha-1)-R\alpha +A_0}{\alpha}+\frac{A_1}{A_0}-\frac{B_1}{B_0}+B_0-A_0,\\
\mathcal{K}_4=&LB_0\bigg(\frac{R_1}{R}-\frac{L_1}{L}\bigg)+\frac{A_0^2}{B_0}\left(L_1-\frac{R_1}{e^{V}}\right),
\mathcal{K}_5=LB_0\left(\frac{L_1}{L}-\frac{R_1}{R}\right)+\frac{A_0^2}{B_0}\left(L_2-\frac{R_2}{e^{V}}\right),\\
\mathcal{K}_6=&LB_0\left(\frac{R_1}{R}-\frac{L_1}{L}\right)+B_0\left(L_1-\frac{R_1}{e^{V}}\right),\
\mathcal{K}_7=LB_0\left(\frac{L_1}{L}-\frac{R_1}{R}\right)+B_0\left(L_2-\frac{R_2}{e^{V}}\right).
\end{align*}
\end{cor}

To end this section, we point out that the expansions of $c_1^{[1]}$, $c_2^{[1]}$, $c_1^{[2]}$ and $c_2^{[2]}$ start with the first order terms in $\nu$, while those for $c_3^{[1]}$ and $c_3^{[2]}$ have singular terms. On the other hand, the expansions of $\phi^{[1]}$ and $\phi^{[2]}$ contain the term $\ln{\nu}$. These forms of  expansions are more difficult to guess from the governing system \eqref{MC}. It is the further reduction to \eqref{F(A)} in \cite{BWZ} that makes our initial guess for $A(\nu)$ in $\nu$ possible.

To illustrate the asymptotic coefficient structure derived in this section, we plot several
representative flux coefficients under four boundary scenarios in Figure~1. The figure is
intended as an overview of the large-charge expansion and will serve as a visual reference
for the qualitative analysis in Section~4.

%%%%%%%%%%%%%%%%%%%%%%%%%%%%%%%%%%%%%
%%%%%%%%%%%%%%%%%%%%%%%%%%%%%%%%%%%%%
\section{Large permanent charge effects on individual fluxes}\label{Eprop}
\setcounter{equation}{0}
%%%%%%%%%%%%%%%%%%%%%%%%%%%%%%%%%%%%%
%%%%%%%%%%%%%%%%%%%%%%%%%%%%%%%%%%%%%
In this section, we consider the effects on the individual fluxes $J_k(V), k=1,2,3$ from large permanent charges under electroneutrality boundary conditions. Of particular interest is the competition between two cations in terms of \[D_1J_1(V)-D_2J_2(V)=\nu(D_1J_{11}(V)-D_2J_{21}(V))+o(\nu)\] due to the fact that $J_{10}(V)=J_{20}(V)=0$.  This indicates that the leading terms $J_{11}$ and $J_{21}$ associated with the two cations actually dominate the individual fluxes $J_1(V)$ and $J_2(V)$, respectively, when the permanent charge is large. Therefore, the study of the competition surprisingly provides the exact information for the selectivity of ion channels that we have been striving for years.

Recall from \eqref{B0} and \eqref{B1}, 
together with $L=L_3=L_1+L_2$ and $R=R_3=R_1+R_2$, the following scaling law can be verified directly.
\begin{prop}\label{sca}
For $k=1,2,3$, the quantities $J_{k0}=J_{k0}(V; L_1, L_2, L_3, R_1, R_2, R_3)$ scale linearly in $(L_1, L_2, L_3, R_1, R_2, R_3)$, while $J_{k1}=J_{k1}(V; L_1, L_2, L_3, R_1, R_2, R_3)$ scale quadratically in $(L_1, L_2, L_3, R_1, R_2, R_3)$. That is, for any $s>0$,
\begin{align*}
J_{k0}(V; sL_1, sL_2, sL_3, sR_1, sR_2, sR_3)=&sJ_{k0}(V; L_1, L_2, L_3, R_1, R_2, R_3),\\
J_{k1}(V; sL_1, sL_2, sL_3, sR_1, sR_2, sR_3)=&s^2J_{k1}(V; L_1, L_2, L_3, R_1, R_2, R_3).
\end{align*}
\end{prop}
\begin{rem}\label{scr}
While the linear scaling of \(J_{k0}\) is expected, the quadratic scaling of \(J_{k1}\) reveals that large permanent charges significantly amplify the impact of boundary concentrations on ionic fluxes. This contrasts sharply with the small permanent charge regime studied in \cite{BWZ}, where \(J_{k1}\) remains invariant to boundary concentrations (Lemma 3.2, \cite{BWZ}). Such a discrepancy underscores the profound influence of large permanent charges on ion channel selectivity. This finding aligns with observations in \cite{ZL}, further validating the unique physical phenomena driven by high charge densities.

\end{rem}

\subsection{Large permanent charge effects on the fluxes of cations}\label{PEC}
To examine the large permanent charge effects on the flow of the cations, we focus on the leading term $J_{k1}(V)$ for $k=1,2$,  particularly, their signs, which provides insights into the monotonicity of the fluxes $J_k(V)$ in the large permanent charge.  

To get started, we rewrite  $J_{k1}(V),\ k=1,2$ in \eqref{B1} as follows: 
\begin{align}\label{J_11}
\begin{split}
J_{11}(V)=&\frac{\big[(e^VL-R)L\omega_4+F_1(V)F_2(V)\big]\omega_1^2}{4H(1)(\beta-\alpha)L\omega_2^2\omega_4},\\
J_{21}(V)=&\frac{\big[(e^VL-R)L\omega_4-F_1(V)F_2(V)\big]\omega_1^2}{4H(1)(\beta-\alpha)L\omega_2^2\omega_4},
\end{split}
\end{align}
where
\begin{align}\label{F1F2}
\begin{split}
&F_1(V)=(L_1-L_2)(e^VL-R)+2(L_1R_2-L_2R_1),\ F_2(V)=\ln\frac{e^V\omega_1^2}{L\omega_2^2}.
\end{split}
\end{align}

The following results can be established.

\begin{thm}\label{J11}
Under the assumption of $L>R$, one has 
\begin{itemize}
\item[\upshape{(i)}] $J_{11}(V)>0$ if one of the following conditions holds
\begin{itemize}
\item[\upshape{(i1)}] $\frac{L_2}{L_1}<1<\frac{R_2}{R_1}$, $\frac{R}{L}>-3\frac{L_1-L_2}{R_1-R_2}$, $\frac{1-\beta}{\alpha}>\frac{4(L_1-L_2)R}{R(R_2-R_1)+3L(L_2-L_1)}$ and $V>V_1^{(1)}$, where $V_1^{(1)}\geq V_{2c}$ is a unique zero of $J_{11}(V)$; 
\item[\upshape{(i2)}] $\frac{L_2}{L_1}<1<\frac{R_2}{R_1}$, $\frac{R}{L}>-3\frac{L_1-L_2}{R_1-R_2}$, $\frac{1-\beta}{\alpha}<\frac{4(L_1-L_2)R}{R(R_2-R_1)+3L(L_2-L_1)}$ and $V>\ln{\frac{L}{R}}$;
\item[\upshape{(i3)}] $\frac{L_2}{L_1}<1<\frac{R_2}{R_1}$, $\frac{R}{L}<-3\frac{L_1-L_2}{R_1-R_2}$ and $V>\ln{\frac{L}{R}}$;
\item[\upshape{(i4)}] $\max\left\{\frac{L_2}{L_1}, \frac{R_2}{R_1}\right\}<1$, $L>\frac{R_1^2-R_2^2}{L_1-L_2}$ and $V>\ln{\frac{L}{R}}$.
\end{itemize}
\item[\upshape{(ii)}] There exists a unique potential $V_1^{(2)}$ such that $J_{11}(V)<0$ for $V<V_1^{(2)}$ if, in addition, one of the  following conditions holds
\begin{itemize}
\item[\upshape{(ii1)}] $\min\left\{\frac{L_2}{L_1}, \frac{R_2}{R_1}\right\}>1$, and in this case,  $V_1^{(2)}\leq V_{1c}$;
\item[\upshape{(ii2)}] $\frac{L_2}{L_1}<1<\frac{R_2}{R_1}$, $\frac{R}{L}<-3\frac{L_1-L_2}{R_1-R_2}$, and in this case, $V_1^{(2)}\leq \min\lbrace V_{1c}, V_{2c}\rbrace$;
\item[\upshape{(ii3)}] $\frac{L_2}{L_1}<1<\frac{R_2}{R_1}$, $\frac{R}{L}>-3\frac{L_1-L_2}{R_1-R_2}$, $\frac{1-\beta}{\alpha}<\frac{4(L_1-L_2)R}{R(R_2-R_1)+3L(L_2-L_1)}$, and in this case,  $V_1^{(2)}\leq \min\lbrace V_{1c}, V_{2c}\rbrace$;
\item[\upshape{(ii4)}] $\frac{L_2}{L_1}<1<\frac{R_2}{R_1}$, $\frac{R}{L}>-3\frac{L_1-L_2}{R_1-R_2}$, $\frac{1-\beta}{\alpha}>\frac{4(L_1-L_2)R}{R(R_2-R_1)+3L(L_2-L_1)}$, and in this case $V_1^{(2)}\leq V_{1c}$.
\end{itemize}
\end{itemize}
Here $V_{1c}$ and $V_{2c}$ are zeros of functions $g_1(V)$ and $g_2(V)$, respectively, defined by
\begin{align}\label{g1g2}
\begin{split}
g_1(V)=&-L^2(\omega_4+2)-L(L_1-L_2)\Big(V-\ln{L}+2\ln{\frac{\omega_1}{\omega_2}}\Big),\\
g_2(V)=&-4(L_1-L_2)\sqrt{e^VL}\omega_2+(1-\beta)\big[(L_1-L_2)(e^VL-R)\\&
+2(L_1R_2-L_2R_1)\big].
\end{split}
\end{align}
\end{thm}

\begin{proof}
We will just prove case (i1), and other cases can be discussed similarly. We introduce a function $f(V)$ given by
%\begin{align*}
$f(V)=-(e^VL-R)L\omega_4-F_1(V)F_2(V).
$ %\end{align*}
Note that the sign of $J_{11}(V)$ in \eqref{J_11} is determined by the factor $\ln{L}-\ln{R}-V$ and the function $f(V)$. Note also  that $\omega_4<0$ (resp. $\omega_4>0$) for $V<\ln{\frac{L}{R}}$ (resp. $V>\ln{\frac{L}{R}}$).  The sign of $J_{11}(V)$ is then dominated by the sign of $f(V)$. 
Direct calculation gives 
\begin{align*}
\begin{split}
f'(V)
=&-e^VL^2\omega_4-(e^VL-R)L-(L_1-L_2)e^VL\Big(V-\ln{L}+2\ln{\frac{\omega_1}{\omega_2}}\Big)\\
&-\left[(L_1-L_2)(e^VL-R)+2(L_1R_2-L_2R_1)\right]\frac{\alpha \sqrt{R}}{\omega_2},\\
f''(V)
=&e^V\bigg(g_1(V)+\frac{\alpha\sqrt{LR}}{2\sqrt{e^V}\omega_2^2}g_2(V)\bigg).
\end{split}
\end{align*}

For the function $g_1(V)$, one has $g_1'(V)=-L\cdot\frac{(L_1+L_2)(1-\beta)\sqrt{e^VL}+2L_1\alpha \sqrt{R}}{\omega_2}<0,$\\ 
%\begin{align*}\begin{split}
%&g_1'(V)=-L\cdot\frac{(L_1+L_2)(1-\beta)\sqrt{e^VL}+2L_1\alpha \sqrt{R}}{\omega_2}<0,\\
$\displaystyle{\lim_{V\to -\infty}g_1(V)=\lim_{V\to -\infty}-2L_1LV=\infty}$ and  $\displaystyle{\lim_{V\to \infty}g_1(V)=\lim_{V\to \infty}-L^2V=-\infty.}$
%\end{split}\end{align*}
Therefore,  there exists a unique zero $V_{1c}$ of $g_1(V)$, such that $g_1(V)>0$ as $V<V_{1c}$ and  $g_1(V)<0$ as $V>V_{1c}$.

For $g_2(V)$, one gets $g_2'(V)=(L_2-L_1)\sqrt{e^VL}\big[3(1-\beta)\sqrt{e^VL}+2\alpha \sqrt{R}\big]<0$,\\ % and 
%\begin{align*}
%\begin{split}
%&g_2'(V)=-(L_1-L_2)\sqrt{e^VL}\left[3(1-\beta)\sqrt{e^VL}+2\alpha \sqrt{R}\right]<0,\\
$\displaystyle{\lim_{V\to -\infty}g_2(V)=-(1-\beta)L(R_1-R_2)>0}$ and  $\displaystyle{ \lim_{V\to \infty}g_2(V)=-\infty}$
%\end{split}
%\end{align*}
for $L_1>L_2$ and $R_1<R_2$. This implies that there exists a unique zero $V_{2c}$ of $g_2(V)$, such that $g_2(V)>0$ for $V<V_{2c}$, while $g_2(V)<0$ for $V>V_{2c}$.

Note that $g_1\left(\ln(L/R)\right)=-2L^2<0$ and 
$g_2\left(\ln(L/R)\right)=-4L(L_1-L_2)\alpha+\frac{L}{R}[R(R_2-R_1)-3L(L_1-L_2)](1-\beta)>0$
for $\frac{R}{L}>-3\frac{L_1-L_2}{R_1-R_2}$ and $\frac{1-\beta}{\alpha}>\frac{4(L_1-L_2)R}{R(R_2-R_1)+3L(L_2-L_1)}$. One has $V_{1c}<\ln{\frac{L}{R}}$ and $V_{2c}>\ln{\frac{L}{R}}$, and it follows that  $g_1(V)<0$ and $g_2(V)<0$ for $V>V_{2c}$. Therefore, $f''(V)<0$ for $V>V_{2c}$. Together with 
$\displaystyle{\lim_{V\to\infty}f'(V)=-\infty},$ there exists a unique potential $V_1^*$ such that $f'(V)<0$ for $V>V_1^*$, where $V_1^*\geq V_{2c}$. It follows that the function $f(V)$is decreasing and concave down under the condition of $(i1)$. Note that
$\displaystyle{\lim_{V\to\infty}f(V)=-\infty}.$ There exists a unique potential $V_1^{(1)}$ such that $f(V)<0$ for $V>V_1^{(1)}$, where $V_1^{(1)}\geq V_1^*$. It is easy to check that $V_1^{(1)}$ is the unique zero of $J_{11}(V).$ Together with $\omega_4>0$ for $V>\ln{\frac{L}{R}}$, and $V_1^{(1)}>\ln\frac{L}{R}$, we have $J_{11}(V)>0$ for $V\in(V_1^{(1)}, +\infty)$. This completes the proof. 
\end{proof}

\begin{rem}The specific value of the critical potential $V_1^{(2)}$ identified in the case (ii) is different under the conditions stated in (ii1), (ii2), (ii3) and (ii4). We abuse the notation here for convenience. Similar discussion applies to the critical value $V_2^{(2)}$ in Theorem \ref{J21}.
\end{rem}

\begin{thm}\label{J21}
Under the assumption of $L>R$, one has 
\begin{itemize}
\item[\upshape{(i)}] $J_{21}(V)>0$ if one of the following conditions holds
\begin{itemize}
\item[\upshape{(i1)}] $\min\left\{\frac{L_2}{L_1}, \frac{R_2}{R_1}\right\}>1$, $L>\frac{R_1^2-R_2^2}{L_1-L_2}$ and $V>\ln{\frac{L}{R}}$;
\item[\upshape{(i2)}] $\frac{L_2}{L_1}>1>\frac{R_2}{R_1},$ $\frac{R}{L}<-3\frac{L_1-L_2}{R_1-R_2}$and $V>\ln{\frac{L}{R}}$;
\item[\upshape{(i3)}] $\frac{L_2}{L_1}>1>\frac{R_2}{R_1},$ $\frac{R}{L}>-3\frac{L_1-L_2}{R_1-R_2}$, $\frac{1-\beta}{\alpha}<\frac{4(L_1-L_2)R}{R(R_2-R_1)+3L(L_2-L_1)}$ and $V>\ln{\frac{L}{R}}$;
\item[\upshape{(i4)}] $\frac{L_2}{L_1}>1>\frac{R_2}{R_1},$ $\frac{R}{L}>-3\frac{L_1-L_2}{R_1-R_2}$, $\frac{1-\beta}{\alpha}>\frac{4(L_1-L_2)R}{R(R_2-R_1)+3L(L_2-L_1)}$ and $V>V_2^{(1)}$, where $V_2^{(1)}\geq V_{2c}$ is a unique zero of  $J_{21}(V)$. 
\end{itemize}
\item[\upshape{(ii)}] There exists a unique potential $V_2^{(2)}$, the zero of $J_{21}(V)$,  such that $J_{21}(V)<0$ for $V<V_2^{(2)}$ if, in addition, one of  the following conditions holds
\begin{itemize}
\item[\upshape{(ii1)}] $\frac{L_2}{L_1}>1>\frac{R_2}{R_1}$ and $\frac{R}{L}<-3\frac{L_1-L_2}{R_1-R_2}$, and in this case, $V_2^{(2)}\leq \min\lbrace V_{2c}, V_{3c}\rbrace$;
\item[\upshape{(ii2)}] $\frac{L_2}{L_1}>1>\frac{R_2}{R_1}$ and $\frac{R}{L}>-3\frac{L_1-L_2}{R_1-R_2}$, $\frac{1-\beta}{\alpha}<\frac{4(L_1-L_2)R}{R(R_2-R_1)+3L(L_2-L_1)}$, and in this case,  $V_2^{(2)}\leq \min\lbrace V_{2c}, V_{3c}\rbrace$;
\item[\upshape{(ii3)}] $\frac{L_2}{L_1}>1>\frac{R_2}{R_1}$ and $\frac{R}{L}>-3\frac{L_1-L_2}{R_1-R_2}$, $\frac{1-\beta}{\alpha}>\frac{4(L_1-L_2)R}{R(R_2-R_1)+3L(L_2-L_1)}$, and in this case,   $V_2^{(2)}\leq V_{3c}$;
\item[\upshape{(ii4)}] $\max\left\{\frac{L_2}{L_1}, \frac{R_2}{R_1}\right\}<1,$ and in this case,  $V_2^{(2)}\leq V_{3c}$.
\end{itemize}
\end{itemize}
Here $V_{2c}$ is the zero of function $g_2(V)$ in \eqref{g1g2} and $V_{3c}$ is the zero of $g_3(V)$ defined by
$%\begin{align*}
g_3(V)=-L^2(\omega_4+2)+L(L_1-L_2)\big(V-\ln{L}+2\ln{\frac{\omega_1}{\omega_2}}\big).
$%\end{align*}
\end{thm}

%---------------

\medskip

\begin{rem}\label{J12}
This study presents a crucial characterization of the ion flux component \(J_{k1}(V)\) derived from Theorems \ref{J11} and \ref{J21}. This component's sign is shown to depend sensitively on nonlinear interactions involving system parameters, including boundary conditions and channel geometry (defined by \(\alpha \) and \(\beta \)). Critically, because the zeroth-order term, \(J_{k0}(V)\), vanishes for large permanent charges, \(J_{k1}(V)\) becomes the dominant factor for the total flux \(J_{k}(V)\). Therefore, our analysis of \(J_{k1}(V)\) provides deep insight into the selectivity mechanisms of ion channels. These results offer a powerful method for controlling ionic flows by adjusting boundary conditions, thereby guiding future analytical, numerical, and experimental investigations.   
\end{rem}

%-------------------

\subsection{Large permanent charge effects on the flux of the anion}\label{PEA}
In this section, we discuss the large permanent charge effects on the flux of anion $J_3(V)=J_{30}(V)+\nu J_{31}(V)+o(\nu)$. 
For the zeroth order term, the following result can be established.
\begin{lemma}One has 
$J_{30}(V)>0$ for $V<\ln{\frac{L}{R}}$, while  $J_{30}(V)<0$ for $V>\ln{\frac{L}{R}}$.
\end{lemma}

In general, the channel geometry in terms of $\alpha$ and $\beta$ affects the magnitudes of the fluxes $J_k$'s (see \cite{BWZ} for detailed discussion). For large permanent charges, the leading term  of $J_k$ is $J_{k0}$. Note that $J_{10}=J_{20}=0$ which is independent of the channel geometry. However, $J_{30}$, considered to be the function of the parameters $\alpha$ and $\beta$, reads 
$%\begin{align*}
J_{30}(\alpha, \beta)=\frac{2\sqrt{LRe^V}}{H(1)}\frac{\omega_3}{\omega_2}.
$ %\end{align*}
Recall that $\omega_2=(1-\beta)\sqrt{Le^V}+\alpha\sqrt{R}$ and $\omega_3=\sqrt{Le^{-V}}-\sqrt{R}.$ The next result follows directly.
\begin{prop}\label{SN}
For $V\neq \ln{\frac{R}{L}}$, one has  $|J_{30}(\alpha, \beta)|\rightarrow \infty$ as $(\alpha, \beta)\rightarrow (0,1)$.
\end{prop}
\begin{rem}\label{SDCG}
In Proposition \ref{SN}, $(\alpha,\beta)\approx(0,1)$ indicates that, to optimize the large permanent charge effects, the channel neck, within which the permanent charge is constrained, should be ``short", that is, $x_2-x_1\ll 1$,  and ``narrow", that is, the value of $h(x)$ is much smaller for $x\in(x_1,x_2)$ than that for $x\notin(x_1,x_2)$.  Our findings align with the discussion in [6] and validate the observations reported in \cite{JLZ15, ZL} for the PNP model using two oppositely charged ion species

\end{rem}

%----------------

\medskip

\begin{figure}[H]
    \centering
     \includegraphics[width=.57\textwidth]{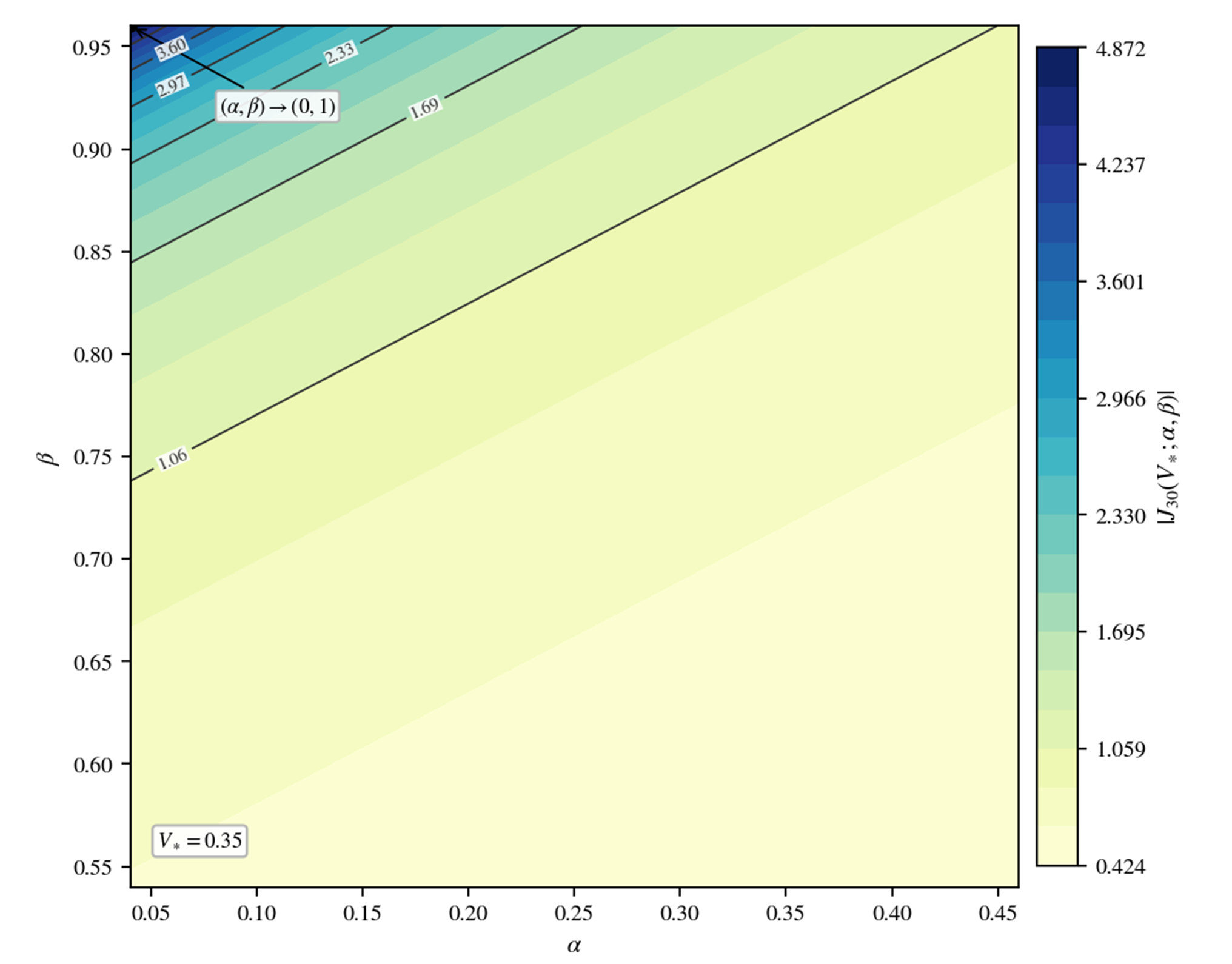}
    \caption{\em
    Geometry amplification map for the leading anion flux coefficient
    $|J_{30}(V_\ast;\alpha,\beta)|$ at the representative voltage $V_\ast=0.35$
    under the boundary condition $L=1.20$ and $R=0.50$. The magnitude of
    $J_{30}$ increases markedly as $(\alpha,\beta)$ approaches the short--narrow
    neck regime $(0,1)$, in agreement with Proposition~\ref{SN} and Remark~\ref{SDCG}.
    The same qualitative geometry-driven amplification was observed in the other
    tested boundary scenarios, which are omitted here to avoid repetitive panels.
    }
    \label{fig:geometry-map}
\end{figure}

To illustrate the geometric amplification effect, we show a representative
heatmap of the leading anion coefficient as a function of $(\alpha,\beta)$. Figure~\ref{fig:geometry-map} visually supports the conclusion of
Proposition~\ref{SN} and Remark~\ref{SDCG} that the effect of the permanent charge is amplified
when the charged neck is short and narrow.

%-------------------

\medskip

The expression of $J_{31}$ can be rewritten as 
$%\begin{equation*}
J_{31}=\frac{((1-\beta)r+\alpha)R^2}{2(\beta-\alpha)((1-\beta)r+\alpha s)^3H(1)}F(r,s),
$ %\end{equation*}
where, with $r=L/R$ and $s=\sqrt{e^{-V}L/R}$, 
\begin{align}\label{Frs}
\begin{split}
F(r,s)=&-2r^2(\beta-\alpha)^2s(s-1)\\
&+\big((1-\beta)r+\alpha\big)(r^2-s^2)\Big[\big((1-\beta)r+\alpha\big)\frac{s\ln{s}}{s-1}-\big((1-\beta)r+\alpha s\big)\Big].
\end{split}
\end{align}
It is easy to see that $J_{31}(V)$ has the same sign as that of $F(r, s),$ which is characterized in the following result, together with the discussion of the large permanent charge impact on the flux $J_3$ of the anion.
\begin{thm}\label{J31}
Let $r=L/R$ and $s=\sqrt{e^{-V}L/R}$. For fixed $\alpha$ and $\beta$, there are two positive functions $r_1^\ast=r_1^\ast(\alpha,\beta)$ and $r_2^\ast=r_2^\ast(\alpha,\beta)$ with $r_1^\ast<r_2^\ast$ such that 
\begin{itemize}
\item[\upshape{(i)}] For $r\in(0, r_1^\ast)\cup(r_2^\ast, \infty)$, there exists a small positive number $\varepsilon_1$ such that, for $s\in(1-\varepsilon_1, 1+\varepsilon_1)$ and $s\neq1$, $J_{30}J_{31}>0$, and hence $J_{30}+J_{31}\nu$ is increasing in $\nu$ (resp. decreasing in $Q$);
\item[\upshape{(ii)}] For $r\in(r_1^\ast, r_2^\ast)$, there exists a small positive number $\varepsilon_2$ such that, for $s\in(1-\varepsilon_2, 1+\varepsilon_2)$ and $s\neq1$, $J_{30}J_{31}<0$, and hence $J_{30}+J_{31}\nu$ is decreasing in $\nu$ (resp. increasing in $Q$).
\end{itemize}
\end{thm} 
\begin{proof} Let $
f(r)=\displaystyle{\lim_{s\rightarrow1}\frac{2F(r,s)}{s-1}}.
$ 
One has $f(r)=(1-\beta)r^4-\big[(1-\beta)^2+\alpha^2+4(\beta-\alpha)^2\big]r^2+\alpha^2.$ 
With $t=r^2$, the above equation is  
a quadratic equation in $t$  with a positive discriminant $\big[(1-\beta)^2-\alpha^2+4(\beta-\alpha)^2\big]^2+16\alpha^2(\beta-\alpha)^2.$ Thus,  $f(t)=0$ have two distinct roots, say $t_1$ and $t_2$ with $t_1<t_2$. Note that 
$t_1+t_2=\frac{(1-\beta)^2+\alpha^2+4(\beta-\alpha)^2}{(1-\beta)^2}>0$ and $ t_1 t_2=\frac{\alpha^2}{(1-\beta)^2}>0.$ One has $t_1>0$ and $t_2>0$,  and $f(t)>0$  for $t\in(0, t_1)\cup(t_2,\infty)$, while $f(t)<0$ for $t\in(t_1,t_2)$. Let $r_1^\ast=\min\left\lbrace\sqrt{t_1}, \sqrt{t_2}\right\rbrace$ and $r_2^\ast=\max\left\lbrace\sqrt{t_1}, \sqrt{t_2}\right\rbrace$, one has 
$f(r)>0$  for $r\in(0, r_1^\ast)\cup(r_2^\ast, \infty)$, and $f(r)<0$ for $r\in(r_1^\ast, r_2^\ast)$. Therefore, as $s\to1$,  one has $\frac{F(r,s)}{s-1}>0$   for $r\in(0, r_1^\ast)\cup(r_2^\ast, \infty)$, and $\frac{F(r,s)}{s-1}<0$ for $r\in(r_1^\ast, r_2^\ast)$. Notice that $J_{30}$ has the same sign as that of $s-1$ and $J_{31}$ has the same sign as that of $F(r,s)$. Our result then follows directly.

\end{proof}

%------------

\medskip

\begin{figure}[H]
    \centering
    \includegraphics[width=0.57\textwidth]{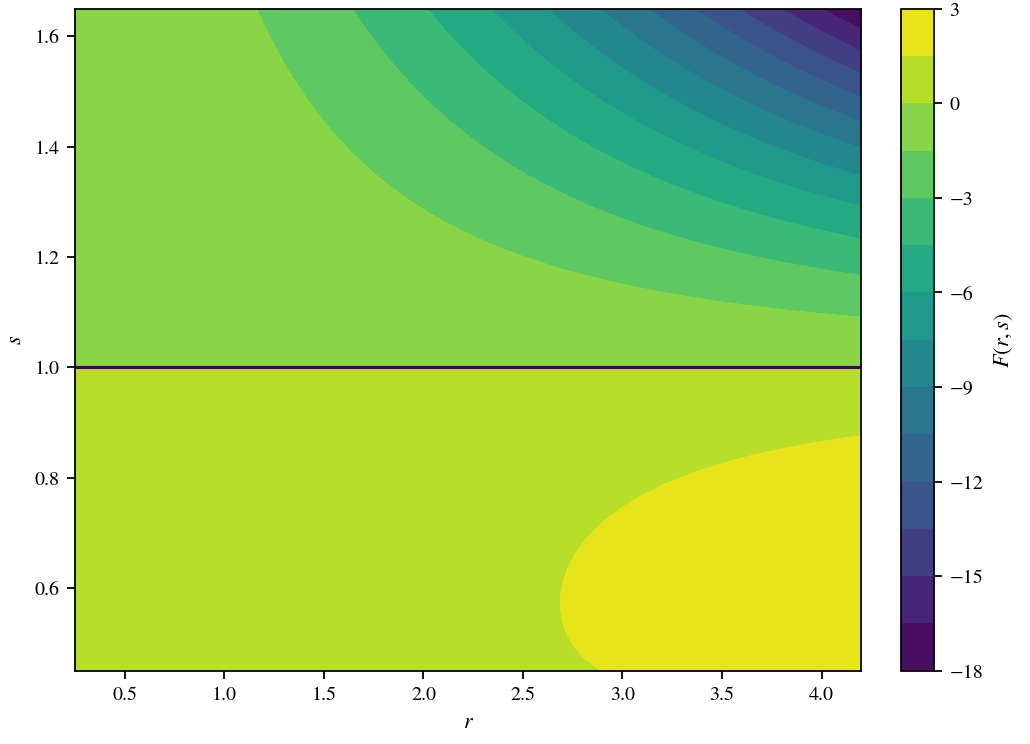}
    \caption{\em Contour plot of the auxiliary function $F(r,s)$ in \eqref{Frs}, used in the proof of Theorem~\ref{J31}. Since $J_{31}$ has the same sign as $F(r,s)$ and $J_{30}$ has the same sign as $s-1$, the sign of $J_{30}J_{31}$ is determined by $(s-1)F(r,s)$, or equivalently by $F(r,s)/(s-1)$ for $s\neq 1$. Thus, near $s=1$, the zero level set of $F(r,s)$ helps identify the parameter regions in which $J_{30}$ and $J_{31}$ have the same sign or opposite signs.}
    \label{fig:Frs-map}
\end{figure}

To clarify the sign structure used in the proof of Theorem~\ref{J31}, we plot the
auxiliary function $F(r,s)$ in Figure~\ref{fig:Frs-map}. Since $J_{30}$ has the sign of $s-1$ and $J_{31}$ has the sign of $F(r,s)$, the sign of $J_{30}J_{31}$ is determined by  $(s-1)F(r,s)$. The figure shows where $F(r,s)$ changes sign and helps visualize the different parameter regimes appearing in the proof.

%---------------

\subsection{Selectivity of ion channels}\label{CS}
We explored the dynamics of competition between two cations within ion channels. Our analysis reveals a surprising mechanism: despite the inhibition of the zeroth-order individual fluxes (\(J_{10}(V)=J_{20}(V)=0\)), the first-order flux terms, \(J_{k1}(V)\), are the primary determinants of ionic selectivity. This counterintuitive result highlights a previously unappreciated aspect of ion channel behavior under the influence of strong permanent charges and complex nonlinear interactions. To get started, we define $\mathcal{J}_{1,2}(V;\nu)$ by
\begin{align}\label{com}
\mathcal{J}_{1,2}(V;\nu)=D_1J_1(V)-D_2J_2(V)=\mathcal{J}_{1,2}^0(V)+\nu\mathcal{J}_{1,2}^1(V)+o(\nu),
\end{align}
where $\mathcal{J}_{1,2}^k(V)=D_1J_{1k}(V)-D_2J_{2k}(V),\ k=0,1.$ Recall that $J_{10}(V)=J_{20}(V)=0$, one has $\mathcal{J}_{1,2}^0(V)=0.$ Correspondingly, 
%\begin{align}\label{com-n}
$\mathcal{J}_{1,2}(V;\nu)=\nu\mathcal{J}_{1,2}^1(V)+o(\nu),$
%\end{align}
where from \eqref{J_11}
\begin{align}
\begin{split}\label{1st-diff}
\mathcal{J}_{1,2}^1(V)
=&\frac{\omega_1^2\left[(D_1-D_2)(e^VL-R)L\omega_4
+(D_1+D_2)F_1(V)F_2(V)\right]}{4H(1)(\beta-\alpha)L\omega_2^2\omega_4}.
\end{split}
\end{align}

Clearly, the term $\mathcal{J}_{1,2}^1(V)$ characterizes the selectivity of ion channels. In particular, the sign of $\mathcal{J}_{1,2}^1(V)$ is critical, which is analyzed below. 
\begin{thm}\label{PSC}
Assume $L>R$. There exists critical potentials $V_3$ and $V_4$ such that 
\begin{itemize}
\item[\upshape{(i)}] $\mathcal{J}_{1,2}^1(V)>0$ if one of the following conditions holds
\begin{itemize}
\item[\upshape{(i1)}]  $1<\frac{L_2}{L_1}<\frac{D_1}{D_2}<\frac{R_2}{R_1}$ and $V<V_3$, where $V_3\leq V_{4c}$;
\item[\upshape{(i2)}] $\frac{R}{L}<-3\frac{L_1-L_2}{R_1-R_2}$, $\frac{D_1}{D_2}<\frac{R_2}{R_1}<1<\frac{L_2}{L_1}$ and $V<V_3$, where $V_3\leq \min\lbrace V_{2c}, V_{4c}\rbrace$;
\item[\upshape{(i3)}] $\frac{R}{L}>-3\frac{L_1-L_2}{R_1-R_2}$, $\frac{D_1}{D_2}<\frac{R_2}{R_1}<1<\frac{L_2}{L_1}$, $\frac{1-\beta}{\alpha}<\frac{4(L_1-L_2)R}{R(R_2-R_1)+3L(L_2-L_1)}$ and $V<V_3$, where $V_3\leq \min\lbrace V_{2c}, V_{4c}\rbrace$;
\item[\upshape{(i4)}]  $\frac{R}{L}>-3\frac{L_1-L_2}{R_1-R_2}$, $\frac{D_1}{D_2}<\frac{R_2}{R_1}<1<\frac{L_2}{L_1}$, $\frac{1-\beta}{\alpha}>\frac{4(L_1-L_2)R}{R(R_2-R_1)+3L(L_2-L_1)}$ and $V<V_3$, where $V_3\leq V_{4c}$;
\item[\upshape{(i5)}] $\frac{R}{L}<-3\frac{L_1-L_2}{R_1-R_2}$, $\frac{D_1}{D_2}>\frac{R_2}{R_1}>1>\frac{L_2}{L_1}$ and $V\in(V_3, \ln{\frac{L}{R}})\cup(\ln{\frac{L}{R}}, \infty)$, where $V_3\geq \max\lbrace V_{2c}, V_{4c}\rbrace$;
\item[\upshape{(i6)}] $\frac{R}{L}>-3\frac{L_1-L_2}{R_1-R_2}$, $\frac{D_1}{D_2}>\frac{R_2}{R_1}>1>\frac{L_2}{L_1}$, $\frac{1-\beta}{\alpha}<\frac{4(L_1-L_2)R}{R(R_2-R_1)+3L(L_2-L_1)}$ and $V\in(V_3, \ln{\frac{L}{R}})\cup(\ln{\frac{L}{R}}, \infty)$, where $V_3\geq \max\lbrace V_{2c}, V_{4c}\rbrace$;
\item[\upshape{(i7)}] $\frac{R}{L}<-3\frac{L_1-L_2}{R_1-R_2}$,  $\frac{L_2}{L_1}<1<\frac{D_1}{D_2}<\frac{R_2}{R_1}$ and $V\in(-\infty, V_3)\cup(V_4, \ln{\frac{L}{R}})\cup(\ln{\frac{L}{R}}, \infty)$, where $V_3\leq \min\lbrace V_{2c}, V_{4c}\rbrace$ and $V_4\geq \max\lbrace V_{2c}, V_{4c}\rbrace$;
\item[\upshape{(i8)}] $\frac{R}{L}>-3\frac{L_1-L_2}{R_1-R_2}$, $\frac{L_2}{L_1}<1<\frac{D_1}{D_2}<\frac{R_2}{R_1}$, $\frac{1-\beta}{\alpha}<\frac{4(L_1-L_2)R}{R(R_2-R_1)+3L(L_2-L_1)}$ and $V\in(-\infty, V_3)\cup(V_4, \ln{\frac{L}{R}})\cup(\ln{\frac{L}{R}}, \infty)$, where $V_3\leq \min\lbrace V_{2c}, V_{4c}\rbrace$ and $V_4\geq \max\lbrace V_{2c}, V_{4c}\rbrace$;
\item[\upshape{(i9)}]  $\frac{R}{L}<-3\frac{L_1-L_2}{R_1-R_2}$,  $\frac{R_2}{R_1}>1>\frac{D_1}{D_2}>\frac{L_2}{L_1}$ and $V<V_3$ where $V_3\leq V_{2c}$;
\item[\upshape{(i10)}]  $\frac{R}{L}>-3\frac{L_1-L_2}{R_1-R_2}$, $\frac{R_2}{R_1}>1>\frac{D_1}{D_2}>\frac{L_2}{L_1}$, $\frac{1-\beta}{\alpha}<\frac{4(L_1-L_2)R}{R(R_2-R_1)+3L(L_2-L_1)}$ and $V<V_3$, where $V_3\leq V_{2c}$;
\item[\upshape{(i11)}]  $\frac{R}{L}>-3\frac{L_1-L_2}{R_1-R_2}$, $\frac{D_1}{D_2}>\frac{R_2}{R_1}>1>\frac{L_2}{L_1}$, $\frac{1-\beta}{\alpha}>\frac{4(L_1-L_2)R}{R(R_2-R_1)+3L(L_2-L_1)}$ and $V>V_3$, where $V_3\geq V_{2c}$;
\item[\upshape{(i12)}] $\frac{R}{L}>-3\frac{L_1-L_2}{R_1-R_2}$, $\frac{1-\beta}{\alpha}>\frac{4(L_1-L_2)R}{R(R_2-R_1)+3L(L_2-L_1)}$,  $\frac{L_2}{L_1}<1<\frac{D_1}{D_2}<\frac{R_2}{R_1}$ and $V\in(-\infty, V_3)\cup(V_4, \infty)$, where $V_3\leq V_{4c}$ and $V_4\geq V_{2c}$;
\item[\upshape{(i13)}] $L>\frac{R_1^2-R_2^2}{L_1-L_2}$, $\max\left\{\frac{L_2}{L_1},\frac{R_2}{R_1}\right\}<1<\frac{D_1}{D_2}$ and $V\in(V_3, \ln{\frac{L}{R}})\cup(\ln{\frac{L}{R}}, \infty)$, where $V_3\geq V_{4c}$;
\item[\upshape{(i14)}] $\max\left\{\frac{R_2}{R_1}, \frac{L_2}{L_1}\right\}<1$,  $\frac{D_1}{D_2}<\min\left\lbrace\frac{L_2}{L_1}, \frac{R_2}{R_1}\right\rbrace$ and $V<V_3$, where $V_3\leq V_{4c}$;
\end{itemize}
\item[\upshape{(ii)}] $\mathcal{J}_{1,2}^1(V)<0$ if one of the following conditions holds
\begin{itemize}
\item[\upshape{(ii1)}] $\min\Big\{\frac{L_2}{L_1}, \frac{R_2}{R_1}\Big\}>1,$ $\frac{D_1}{D_2}>\max\left\lbrace\frac{L_2}{L_1}, \frac{R_2}{R_1}\right\rbrace$ and $V<V_3$, where $V_3\leq V_{4c}$;
\item[\upshape{(ii2)}] $L>\frac{R_1^2-R_2^2}{L_1-L_2}$, $\frac{D_1}{D_2}<1<\min\left\{\frac{L_2}{L_1}, \frac{R_2}{R_1}\right\}$ and $V\in(V_3, \ln{\frac{L}{R}})\cup({\ln{\frac{L}{R}}}, \infty),$ where $V_3\geq V_{4c}$;
\item[\upshape{(ii3)}] $\frac{R}{L}<-3\frac{L_1-L_2}{R_1-R_2}$, $\frac{R_2}{R_1}<1<\frac{D_1}{D_2}<\frac{L_2}{L_1}$ and $V<V_3$, where $V_3\leq V_{2c}$;
\item[\upshape{(ii4)}]  $\frac{R}{L}>-3\frac{L_1-L_2}{R_1-R_2}$, $\frac{R_2}{R_1}<1<\frac{D_1}{D_2}<\frac{L_2}{L_1}$, $\frac{1-\beta}{\alpha}<\frac{4(L_1-L_2)R}{R(R_2-R_1)+3L(L_2-L_1)}$ and $V<V_3$, where $V_3\leq V_{2c}$;
\item[\upshape{(ii5)}]  $\frac{R}{L}<-3\frac{L_1-L_2}{R_1-R_2}$,  $\frac{L_2}{L_1}>1>\frac{D_1}{D_2}>\frac{R_2}{R_1}$ and $V\in(-\infty, V_3)\cup(V_4, \ln{\frac{L}{R}})\cup(\ln{\frac{L}{R}}, \infty)$, where $V_3\leq \min\lbrace V_{2c}, V_{4c}\rbrace$, $V_4\geq \max\lbrace V_{2c}, V_{4c}\rbrace$;
\item[\upshape{(ii6)}]  $\frac{R}{L}>-3\frac{L_1-L_2}{R_1-R_2}$, $\frac{L_2}{L_1}>1>\frac{D_1}{D_2}>\frac{R_2}{R_1}$, $\frac{1-\beta}{\alpha}<\frac{4(L_1-L_2)R}{R(R_2-R_1)+3L(L_2-L_1)}$ and $V\in(-\infty, V_3)\cup(V_4, \ln{\frac{L}{R}})\cup(\ln{\frac{L}{R}}, \infty)$, where $V_3\leq \min\lbrace V_{2c}, V_{4c}\rbrace$, $V_4\geq \max\lbrace V_{2c}, V_{4c}\rbrace$;
\item[\upshape{(ii7)}]  $\frac{R}{L}<-3\frac{L_1-L_2}{R_1-R_2}$,  $\frac{D_1}{D_2}<\frac{R_2}{R_1}<1<\frac{L_2}{L_1}$ and $V\in(V_3, \ln{\frac{L}{R}})\cup(\ln{\frac{L}{R}}, \infty)$, where $V_3\geq \max\lbrace V_{2c}, V_{4c}\rbrace$;
\item[\upshape{(ii8)}]  $\frac{R}{L}>-3\frac{L_1-L_2}{R_1-R_2}$, $\frac{D_1}{D_2}<\frac{R_2}{R_1}<1<\frac{L_2}{L_1}$, $\frac{1-\beta}{\alpha}<\frac{4(L_1-L_2)R}{R(R_2-R_1)+3L(L_2-L_1)}$ and $V\in(V_3, \ln{\frac{L}{R}})\cup(\ln{\frac{L}{R}}, \infty)$, where $V_3\geq \max\lbrace V_{2c}, V_{4c}\rbrace$;
\item[\upshape{(ii9)}] $\frac{R}{L}>-3\frac{L_1-L_2}{R_1-R_2}$, $\frac{L_2}{L_1}>1>\frac{D_1}{D_2}>\frac{R_2}{R_1}$, $\frac{1-\beta}{\alpha}>\frac{4(L_1-L_2)R}{R(R_2-R_1)+3L(L_2-L_1)}$ and $V\in(-\infty, V_3)\cup(V_4, \infty)$, where $V_3\leq V_{4c}$, $V_4\geq V_{2c}$;
\item[\upshape{(ii10)}]  $\frac{R}{L}>-3\frac{L_1-L_2}{R_1-R_2}$, $\frac{D_1}{D_2}<\frac{R_2}{R_1}<1<\frac{L_2}{L_1}$, $\frac{1-\beta}{\alpha}>\frac{4(L_1-L_2)R}{R(R_2-R_1)+3L(L_2-L_1)}$ and $V>V_3$, where $V_3\geq V_{2c}$;
\item[\upshape{(ii11)}]   $\frac{R}{L}<-3\frac{L_1-L_2}{R_1-R_2}$,  $\frac{D_1}{D_2}>\frac{R_2}{R_1}>1>\frac{L_2}{L_1}$ and $V<V_3$, where $V_3\leq \min\lbrace V_{2c}, V_{4c}\rbrace$;
\item[\upshape{(ii12)}]  $\frac{R}{L}>-3\frac{L_1-L_2}{R_1-R_2}$, $\frac{D_1}{D_2}>\frac{R_2}{R_1}>1>\frac{L_2}{L_1}$, $\frac{1-\beta}{\alpha}<\frac{4(L_1-L_2)R}{R(R_2-R_1)+3L(L_2-L_1)}$ and $V<V_3$, where $V_3\leq \min\lbrace V_{2c}, V_{4c}\rbrace$;
\item[\upshape{(ii13)}]  $\frac{R}{L}>-3\frac{L_1-L_2}{R_1-R_2}$, $\frac{D_1}{D_2}>\frac{R_2}{R_1}>1>\frac{L_2}{L_1}$, $\frac{1-\beta}{\alpha}>\frac{4(L_1-L_2)R}{R(R_2-R_1)+3L(L_2-L_1)}$ and $V<V_3$, where $V_3\leq V_{4c}$;
\item[\upshape{(ii14)}] $\frac{R_2}{R_1}<\frac{D_1}{D_2}<\frac{L_2}{L_1}<1$ and $V<V_3$, where $V_3\leq V_{4c}$.
\end{itemize}
\end{itemize}
Here $V_{2c}$ is the zero of the function $g_2(V)$ in \eqref{g1g2} and $V_{4c}$ is the zero of $g_4(V)$ where
\begin{align*}
\begin{split}
g_4(V)=&-(D_1-D_2)L^2(\omega_4+2)-(D_1+D_2)L(L_1-L_2)\Big(V-\ln{L}+2\ln{\frac{\omega_1}{\omega_2}}\Big).
\end{split}
\end{align*}\end{thm}

%-----------------

\medskip

\begin{figure}[H]
    \centering
     \includegraphics[width=0.86\textwidth]{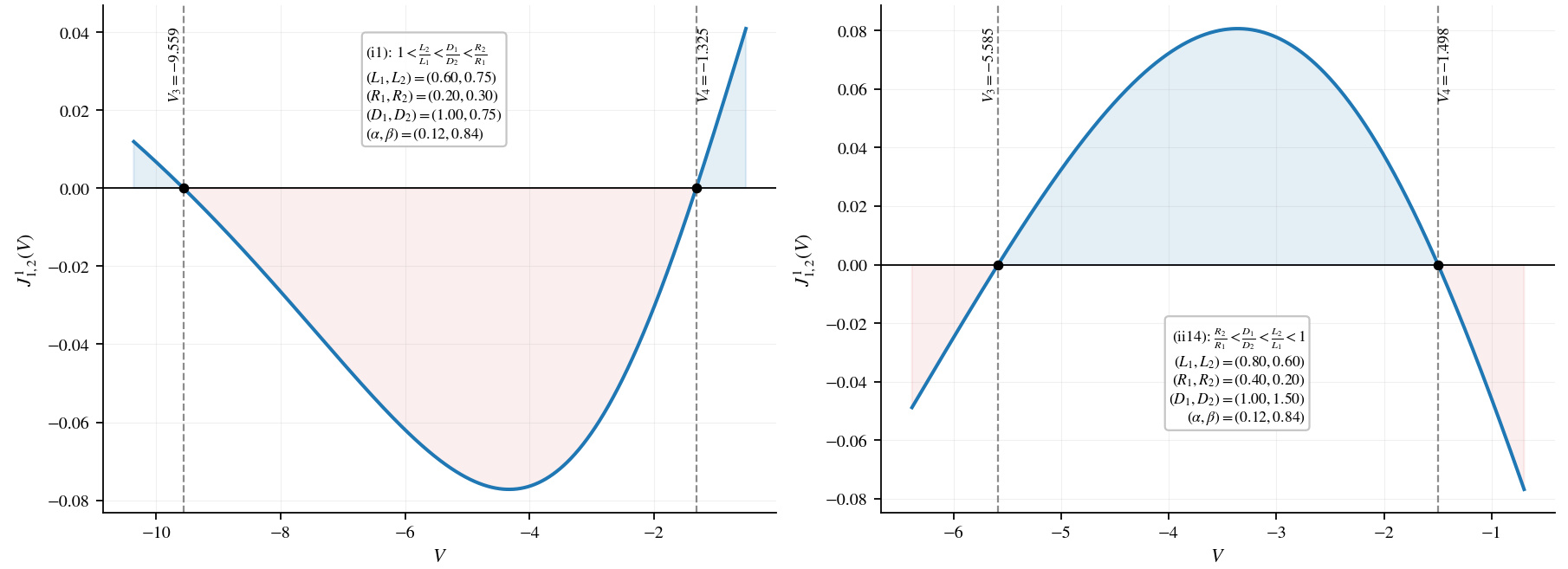}
    \caption{\em Representative plots of the first-order selectivity coefficient $\mathcal{J}^{1}_{1,2}(V)$ from Theorem~\ref{PSC} under two boundary scenarios with $L>R$. The left panel shows a regime in which $\mathcal{J}^{1}_{1,2}(V)$ is predominantly negative over the plotted voltage range, while the right panel shows a regime with a positive interval bracketed by two sign changes. }
    \label{fig:selectivity-panels}
\end{figure}

Figure~\ref{fig:selectivity-panels} provides a direct visualization of
Theorem~\ref{PSC}: depending on the boundary scenario, the first-order selectivity
quantity may remain positive, remain negative, or stay near a weak-selectivity regime
over the plotted voltage interval.

\medskip

%-----------------

\begin{rem}
The selectivity of an ion channel for two cations is characterized by the sign of the flux difference, \(\mathcal{J}_{1,2}\). This flux difference is approximated by a small parameter \(\nu \) (where \(\nu =1/Q_{0}\)) multiplied by a key term, \(\mathcal{J}_{1,2}^1(V)\), where \(Q_{0}\) is a large permanent charge. The sign of the term \(\mathcal{J}_{1,2}^1(V)\) determines selectivity. If \(\mathcal{J}_{1,2}^1(V)>0\), the channel prefers the first cation. If \(\mathcal{J}_{1,2}^1(V)<0\), it prefers the second cation. The sign of \(\mathcal{J}_{1,2}^1(V)\) depends on a combination of factors, including the ratio of the diffusion coefficients (\(D_{1}/D_{2}\)), the boundary concentrations (\(R_{2}/R_{1},L_{2}/L_{1}\)), and specific channel geometry parameters. Although the small parameter \(\nu \) might suggest a small flux difference, this effect is neutralized. This occurs because the permanent charge is located within a``short" channel neck, where the geometric parameter \((\beta -\alpha )\) is also very small. The presence of the term \(1/(\beta -\alpha )\) in the full expression for the flux difference counteracts the smallness of \(\nu \), ensuring that the difference remains significant for determining selectivity. 

\end{rem}

 %%%%%%%%%%%%%%%%%%%%%%%%%%%%
 %%%%%%%%%%%%%%%%%%%%%%%%%%%%  
\section{Concluding remarks and discussions}\label{rem}
\setcounter{equation}{0}
%%%%%%%%%%%%%%%%%%%%%%%%%%%%
%%%%%%%%%%%%%%%%%%%%%%%%%%%%
This study investigates the impact of high-magnitude permanent charges on ionic transport through a quasi-$1$D classical PNP model. Considering a channel populated by two cations and one anion, we utilize geometric singular perturbation analysis to characterize ionic behavior in the limit of strong permanent charge. By treating the reciprocal charge strength \(\nu \) as a perturbation parameter, we obtain closed-form asymptotic approximations for the fluxes. We specifically examine the individual flux components \(J_{k}\) and the selectivity between cations via the weighted difference \(\mathcal{J}_{1,2}(V;\nu )\). Our findings demonstrate that the large-charge regime exhibits distinct physical properties not observed in earlier small-charge models \cite{BWZ, WBZ}, including:
\begin{itemize}
\item {\bf Co-ion exclusion vs. counter-ion response:}  
A strong, positive permanent charge uniformly suppresses co-ion flux (cations) through the channel (Prop. \ref{0th-term}). Conversely, its effect on counter-ions (anions) is more complex, either enhancing or inhibiting transport based on boundary concentrations and channel geometry (Thm. \ref{J31}). These findings emphasize a robust co-ion exclusion effect while revealing a nuanced sensitivity in anion transport.

\item {\bf Scaling laws in boundary concentrations:} We derive non-trivial scaling relations for ionic fluxes relative to boundary concentrations (Prop. \ref{sca}). These laws reveal regimes where concentration shifts trigger distinct flow responses, highlighting how the synergy between high permanent charge and concentration gradients dictates ionic conductance.

\item {\bf Asymptotic flux expansion:} 
Using singular perturbation analysis, we derived explicit formulas for the leading-order correction term \(J_{k1}(V)\) (Theorems \ref{J11} and \ref{J21}), which captures the dominant impact of large permanent charges on ion flux. This characterization confirms that while leading-order cation fluxes vanish due to charge repulsion, the first-order terms quantify how physical parameters drive transport. Consequently, these expressions offer a precise quantitative map of how increasing permanent charge begins to dictate ionic flux.

\item {\bf Selectivity among multiple cations:} We conducted a detailed analysis of cation selectivity under a large positive permanent charge (Theorem \ref{PSC}). By characterizing the selectivity measure \(\mathcal{J}_{1,2}(V;\nu )\)$-$the ratio of weighted ion fluxes$-$to first order in \(\nu \), we found that the sign of the leading-order term \(\mathcal{J}_{1,2}^{1}(V)\) depends on a delicate interplay between ionic diffusion coefficients, boundary concentrations and channel geometry. Specifically, $\mathcal{J}_{1,2}^{1}(V)>0$ indicates a preference for the first cation, while \(\mathcal{J}_{1,2}^{1}(V)<0\) indicates a preference for the second, establishing a rigorous analytic criterion for selectivity in multi-cation systems. Unlike previous studies \cite{BWZ} that relied on small-charge perturbations, our framework treats large permanent charges analytically, offering a novel asymptotic quantification of selectivity in strongly charged environments.

\end{itemize}

Our model intentionally mirrors the framework of the small-charge study \cite{BWZ}, but extends it to the regime of large permanent charges. While this simplified, quasi-one-dimensional approach trades some physical complexity for analytical tractability, it yields explicit formulas for ionic fluxes. These formulas offer clear insights into how high charge densities enforce selective ion transport$-$mechanisms that are often obscured in more complex models. Specifically, our findings on co-ion suppression and cation selectivity provide a rigorous foundation for understanding permselectivity in ion-exchange membranes and can guide the engineering of synthetic nanopores with specific current-voltage characteristics.

%%%%%%%%%%%%%%%%%%%%%%%%%
%%%%%%%%%%%%%%%%%%%%%%%%%
\section{Appendix: Some proofs }\label{appendix}
\setcounter{equation}{0}
%%%%%%%%%%%%%%%%%%%%%%%%%
%%%%%%%%%%%%%%%%%%%%%%%%%
\subsection{Non-existence of singular orbits on  $A=L$}\label{A1A}
 We illustrate that $A=L$ in general does not provide a singular orbit in the sense that, for a given $(Q, L_k, R_k)$, there is a unique $V$ such that $T^m=J_1+J_2+J_3=0$. This is used at the beginning of Subsection \ref{0th}. From Proposition 2.3 in \cite{BWZ}, if  $A=L$, then $c_1^{[1,l]}+c_2^{[1,l]}=c_3^{[1,l]}=L$ and 
\begin{align}\label{AL1}
\phi^{[1,l]}=\phi^{[1]}-\frac{1}{2}\ln{\frac{c_3^{[1]}}{c_1^{[1]}+c_2^{[1]}}}=\phi^{[1]}-\ln{\frac{L}{c_1^{[1]}+c_2^{[1]}}}.
\end{align}

For $x\in(0, x_1),$ it follows from the system  (2.10) in \cite{BWZ} that 
\begin{align}\label{AL2}
\begin{split}
T^m=&0, \ c_1(x)+c_2(x)=L,\
\phi(x)=V-\frac{J_1+J_2}{L}H(x), \
 \phi^{[1,l]}=\phi(x_1).%V-\frac{J_1+J_2}{L}H(x_1).
\end{split}
\end{align}

For $x\in(b,1)$, it follows from Proposition 2.3 and the system (2.10) in \cite{BWZ} that 
\begin{align}\label{AL3}
\phi^{[2,r]}=\phi^{[2]}-\frac{1}{2}\ln{\frac{c_3^{[2]}}{c_1^{[2]}+c_2^{[2]}}}=\phi^{[2]}-\ln{\frac{R}{c_1^{[2]}+c_2^{[2]}}},
\end{align}
and
\begin{align}\label{AL4}
\begin{split}
T^m=&0, \quad c_1(x)+c_2(x)=R,\quad \phi(x)=\phi^{[2,r]}-\frac{J_1+J_2}{R}\left(H(x)-H(x_2)\right), \\
\phi^{[2,r]}=&\frac{J_1+J_2}{R}\left(H(1)-H(x_2)\right).
\end{split}
\end{align}
For $x\in(a,b)$, substituting $Q_j=Q_2=2Q$ into (2.10) in \cite{BWZ} yields
\begin{align*}
\begin{split}
&Q\phi(x)-\left(c_1(x)+c_2(x)\right)=Q\phi^{[1,r]}-\big(c_1^{[1,r]}+c_2^{[1,r]}\big)=Q\phi^{[2,l]}-\big(c_1^{[2,l]}+c_2^{[2,l]}\big),\\
&(c_1(x)+c_2(x)+Q)^2=\big(c_1^{[1,r]}+c_2^{[1,r]}+Q \big)^2-2Q(J_1+J_2)\big(H(x)-H(x_1)\big),
\end{split}
\end{align*}
which further induces that
\begin{align}\label{AL5}
\begin{split}
&J_1+J_2=-J_3=\frac{\big(c_1^{[1,r]}+c_2^{[1,r]}+Q\big)^2-\big(c_1^{[2,l]}+c_2^{[2,l]}+Q\big)^2}{2Q\left(H(x_2)-H(x_1)\right)},\\
&\phi^{[2,l]}-\phi^{[1,r]}=\frac{c_1^{[2,l]}+c_2^{[2,l]}-c_1^{[1,r]}-c_2^{[1,r]}}{Q}.
\end{split}
\end{align}
With $A=L$ and $B=R$, from (2.20) in \cite{BWZ}, we have
\begin{align*}
\begin{split}
C^{[1]}&=\big(\sqrt{Q^2+L^2}-Q\big)e^{\frac{\sqrt{Q^2+L^2}-L}{Q}}, \quad c_3^{[1]}=\frac{L^2}{\sqrt{Q^2+L^2}-Q}e^{-\frac{\sqrt{Q^2+L^2}-L}{Q}},\\
C^{[2]}&=\big(\sqrt{Q^2+R^2}-Q\big)e^{\frac{\sqrt{Q^2+R^2}-R}{Q}}, \quad c_3^{[2]}=\frac{R^2}{\sqrt{Q^2+R^2}-Q}e^{-\frac{\sqrt{Q^2+R^2}-R}{Q}}.
\end{split}
\end{align*}
Therefore,
\begin{align}\label{AL6}
\begin{split}
&\phi^{[1]}-\phi^{[1,r]}%=\ln{\frac{\sqrt{Q^2+L^2}-Q}{C^{[1]}}}
=-\frac{\sqrt{Q^2+L^2}-L}{Q},\quad
\phi^{[2]}-\phi^{[2,l]}%=\ln{\frac{\sqrt{Q^2+R^2}-Q}{C^{[2]}}}
=-\frac{\sqrt{Q^2+R^2}-R}{Q},\\
&c_1^{[1,r]}+c_2^{[1,r]}%=C^{[1]}e^{\phi^{[1]}-\phi^{[1,r]}}
=\sqrt{Q^2+L^2}-Q,\quad
c_3^{[1,r]}%=c_3^{[1]}e^{-\left(\phi^{[1]}-\phi^{[1,r]}\right)}
=\sqrt{Q^2+L^2}+Q,\\
&c_1^{[2,l]}+c_2^{[2,l]}%=C^{[2]}e^{\phi^{[2]}-\phi^{[2,l]}}
=\sqrt{Q^2+R^2}-Q,\quad
c_3^{[2,l]}%=c_3^{[2]}e^{-\left(\phi^{[2]}-\phi^{[2,l]}\right)}
=\sqrt{Q^2+R^2}+Q.
\end{split}
\end{align}
From \eqref{AL5} and \eqref{AL6}, one gets
\begin{align*}
J_1+J_2=-J_3=\frac{L^2-R^2}{2Q\left(H(x_2)-H(x_1)\right)}, \quad \phi^{[2,l]}-\phi^{[1,r]}=\frac{\sqrt{Q^2+R^2}-\sqrt{Q^2+L^2}}{Q}.
\end{align*}
Note also from \eqref{AL6} that
$%\begin{align*}
\phi^{[2,l]}-\phi^{[1,r]}=\phi^{[2]}-\phi^{[1]}+\frac{\sqrt{Q^2+R^2}-R}{Q}-\frac{\sqrt{Q^2+L^2}-L}{Q}.
$ %\end{align*}
One then has
\begin{align}\label{AL7}
\phi^{[2]}-\phi^{[1]}=\frac{R-L}{Q}.
\end{align}
From \eqref{AL1} and \eqref{AL2} for $\phi^{[1,l]}$ and \eqref{AL3} and \eqref{AL4} for $\phi^{[2,r]}$, one has
\begin{align*}
&\phi^{[1]}+\ln{\frac{\sqrt{Q^2+L^2}-Q}{L}}+\frac{\sqrt{Q^2+L^2}-L}{Q}=V-\frac{H(x_1)}{2\left(H(x_2)-H(x_1)\right)Q}\frac{L^2-R^2}{L},\\
&\phi^{[2]}+\ln{\frac{\sqrt{Q^2+R^2}-Q}{R}}+\frac{\sqrt{Q^2+R^2}-R}{Q}=\frac{H(1)-H(x_2)}{2\left(H(x_2)-H(x_1)\right)Q}\frac{L^2-R^2}{R},
\end{align*}
which gives
\begin{align}\label{AL8}
\begin{split}
\phi^{[2]}-\phi^{[1]}=&-V+\frac{\big(\left(H(1)-H(x_2)\right)L+H(x_1)R\big)(L^2-R^2)}{2(H(x_2)-H(x_1))LRQ}
+\frac{R-L}{Q}\\&
+\ln{\frac{\sqrt{Q^2+L^2}-Q}{\sqrt{Q^2+R^2}-Q}}+\ln\frac{R}{L}+\frac{\sqrt{Q^2+L^2}-\sqrt{Q^2+R^2}}{Q}.
\end{split}
\end{align}
Substituting \eqref{AL7} into \eqref{AL8}, one has, if $A=L$ such that $T^m=J_1+J_2+J_3=0$, then
%\begin{align*}
$$V=\frac{\big(\left(H(1)-H(x_2)\right)L+H(x_1)R\big)(L^2-R^2)}{2(H(x_2)-H(x_1))LRQ}+\ln{\frac{\sqrt{Q^2+L^2}-Q}{\sqrt{Q^2+R^2}-Q}}+\ln{\frac{R}{L}}%\\&
+\frac{\sqrt{Q^2+L^2}-\sqrt{Q^2+R^2}}{Q}.
$$%\end{align*}
\subsection{Proof of Proposition \ref{F-G}}

We first prove the existence and uniqueness of $A_1.$ To get started, we introduce $G(A,\nu)=\nu F(A, \nu)$, that is,
%\begin{align}\label{G}
$G(A, \nu)=e^{-T^my}\left(\sqrt{1+\nu^2A^2}+\frac{T^c}{T^m}\right)-\sqrt{1+\nu^2B^2}-\frac{T^c}{T^m}.
$ %\end{align}
Note that $G(A, \nu)$ is smooth near $(A_0, 0)$, and for $\nu\neq 0$, $G(A, \nu)=0$ is equivalent to $F(A, \nu)=0$.
Direct calculation leads to
 $G(A,0)=0$ and 
\begin{align}\label{G'}
\begin{split}
G_{\nu}(A, \nu)&=e^{-T^my}\left(\frac{A^2\nu}{\sqrt{1+\nu^2 A^2}}+\partial_{\nu}\frac{T^c}{T^m}\right)-\frac{T^m}{e^{T^my}}\left(\sqrt{1+\nu^2 A^2}+\frac{T^c}{T^m}\right)\partial_{\nu}y\\&
\quad-\frac{y}{e^{T^my}}\left(\sqrt{1+\nu^2 A^2}+\frac{T^c}{T^m}\right)\partial_{\nu}T^m -\partial_{\nu}\frac{T^c}{T^m}-\frac{B^2\nu}{\sqrt{1+\nu^2 B^2}}\\
&=-(T^c+T^m)Y_1(A)+O(\nu).
\end{split}
\end{align}
Comparing $G_{\nu}(A, \nu)$ with $F(A, \nu)$ in \eqref{Fnu1}, one has $G_{\nu}(A, 0)=F(A, 0)=0$. In particular, $G_{\nu}(A_0, 0)=F(A_0, 0)=0$. With further calculation, together with $A_0$ and $B_0$ from \eqref{A0}, one gets
\begin{align}\label{G''2}
\begin{split}
G_{A\nu}(A_0,0)=\frac{4(\alpha-\beta)\omega_2\omega_3}{\alpha\omega_1\omega_4}>0,\
G_{\nu \nu}(A_0,0)=\frac{4LRe^V(\beta-\alpha)^2\omega_3^2}{\omega_2^2\omega_4}
+\frac{(e^VL-R)\omega_1^2}{\omega_2^2}.
\end{split}
\end{align}
We now consider the flowing Hamiltonian system
\begin{align}\label{Ham}
A'=G_{\nu}(A, \nu), \quad \nu'=-G_A(A,\nu),
\end{align}
with the Hamiltonian function given by $G(A, \nu)$. Note that $(A, \nu)=(A_0, 0)$ is an equilibrium.  The linearization at $(A_0, 0)$ is 
%\[
$\begin{pmatrix}
 G_{A\nu}(A_0,0) & G_{\nu \nu}(A_0,0)\\
 0 & -G_{A\nu}(A_0,0)
 \end{pmatrix},
$ % \]
with eigenvalues $\pm G_{A\nu}(A_0,0)$, which implies that it is hyperbolic. The eigenvector associated to $G_{A\nu}(A_0,0)>0$ is $(1,0)^T$ and that corresponds to $-G_{A\nu}(A_0,0)<0$ is $(\rho,1)^T$ where $\rho=-\frac{G_{\nu \nu}(A_0,0)}{2G_{A\nu}(A_0,0)}.$ Thus,  there are stable manifold $W^s$ and unstable manifold $W^u$ through $(A_0,0)$. Furthermore, at $(A_0, 0)$, $W^u$ is tangent to $(1,0)^T$, while $W^s$ is tangent to $(\rho,1)^T$.

Notice that $\lbrace\nu=0\rbrace$ is invariant and is  tangent to $(1,0)^T$. Therefore, $W^u$ is determined by $\nu=0$ that is, from \eqref{Fnu2},  a solution of $G(A,\nu)=\nu F(A,\nu)=0$ but is not a solution of $F(A,\nu)=0$. Recall that $W^s$ is tangent to $(\rho, 1)^T$ at $(A_0,0)$, therefore, locally close to $(A, \nu)=(A_0,0)$, $W^s$ is determined by the smooth function $A(\nu)=A_0+\rho \nu+O(\nu^2)$. Hence, 
\begin{equation}\label{A1rho}
A_1=\rho=-\frac{G_{\nu \nu}(A_0, 0)}{2G_{A \nu}(A_0, 0)}.
\end{equation}
Substituting expressions for $G_{A \nu}(A_0, 0)$ and $G_{\nu \nu}(A_0, 0)$ in \eqref{G''2} into \eqref{A1rho} gives the formula for $A_1$ in \eqref{A1}.
It then follows from \eqref{Fsystnu} that  
\begin{align}\label{b1}
B_1=-\frac{1-\beta}{\alpha}A_1.
\end{align}
Again from \eqref{Fsystnu}, 
\begin{align*}
J_1+J_2=&\frac{T^m+T^c}{2}=\frac{L-A}{H(x_1)\ln{\frac{BL}{AR}}}\bigg(V+\ln{\frac{L}{R}}+\ln{\frac{\sqrt{1+\nu^2 B^2}-1}{\sqrt{1+\nu^2 A^2}-1}}+\sqrt{1+\nu^2 B^2}\\&
-\sqrt{1+\nu^2 A^2} +\frac{\beta-\alpha}{\alpha}(L-A)\nu \bigg).
\end{align*}
Note also that
%\begin{align*}\begin{split}
$\ln{\frac{\sqrt{1+\nu^2 B^2}-1}{\sqrt{1+\nu^2 A^2}-1}}
=2\ln{\frac{B_0}{A_0}}+2\big(\frac{B_1}{B_0}-\frac{A_1}{A_0}\big)\nu+O(\nu^2).
$ %\end{split}\end{align*}
Together with $V+\ln{\frac{L}{R}}+2\ln{\frac{B_0}{A_0}}=0$, one has
%\begin{align*}
$J_{11}+J_{21}=\frac{L-A_0}{H(x_1)\ln{\frac{B_0L}{A_0R}}}\big[2\big(\frac{B_1}{B_0}-\frac{A_1}{A_0}\big)+\frac{\beta-\alpha}{\alpha}(L-A_0)\big].
$ %\end{align*}
From \eqref{A0},  \eqref{A1}, and \eqref{b1}, we have
%\begin{align}\label{J11+J21}
$J_{11}+J_{21}=\frac{e^VL-R}{2H(1)(\beta-\alpha)}\left(\frac{\omega_1}{\omega_2}\right)^2=2P_1.
$ %\end{align}
It then follows from  $T^m=2\frac{L-A}{H(x_1)}$ that  $J_{31}=-2\frac{A_1}{H(x_1)}-(J_{11}+J_{21}).$
Similar discussion leads to 
%\begin{align}\label{J11-J21}
%\begin{split}
$J_{11}-J_{21}=-\frac{2\alpha (L\sqrt{R}-R\sqrt{e^V L})P_2}{\omega_4\omega_2H(x_1)}.
$ %\end{split} \end{align} 
One then obtains the expression for $J_{11}$ and $J_{21}$.
From the last two equations in \eqref{Fsystnu}, $y$ can be written as 
%\begin{equation*}
$y=\frac{\frac{\beta-\alpha}{\alpha}(L-A_0)\nu-\frac{\beta-\alpha}{\alpha}A_1\nu ^2+\frac{B_0^2-A_0^2}{2}\nu^2+O(\nu^3)}{J_{30}-T_1^c\nu+O(\nu^2)}.
$ %\end{equation*}
Expanding $y$ along $\nu=0$ to the second order gives %\begin{equation*}
$y_2=\frac{1}{J_{30}}\left[\frac{B_0^2-A_0^2}{2}-\frac{\beta-\alpha}{\alpha}A_1+\frac{\beta-\alpha}{2}H(1)T_1^c\right].
$ %\end{equation*}
With further simplification, one has $y_2=0$. This completes the proof.

To end this section, we point out that although the proof strategy aligns with \cite{ZL}, our derivation involves unique complexities that go beyond the original application.

\section*{Funding declaration}
J.~Chen is supported by the National Natural Science Foundation of China (No.~12401223). H.~Mofidi is supported from the National Natural Science Foundation of China (No.~1241101557). M.~Zhang is supported by the Simons Foundation (No.~628308).
%-----------------

\section*{Conflict of Interest} There is no conflict of interest for all authors in current work.
\bibliographystyle{amsplain}

\begin{thebibliography}{}

\bibitem {AEL} N. Abaid, R. S. Eisenberg, and W. Liu, Asymptotic expansions of I-V relations via a Poisson-Nernst-Planck system. {\em SIAM J. Appl. Dyn. Syst.,} {\bf 7} (2008),  1507-1526.

\bibitem{Bar} V. Barcilon, Ion flow through narrow membrane channels: Part I. {\em SIAM J. Appl. Math.} {\bf 52} (1992),1391-1404.

\bibitem {BCE} V. Barcilon,  D.-P. Chen and R. S. Eisenberg, Ion flow through narrow membrane channels: Part II. {\em SIAM J. Appl. Math.,} {\bf 52} (1992),   1405-1425.

\bibitem{BCZ} P. W. Bates, J. Chen and M. Zhang, Dynamics of ionic flows via Poisson-Nernst-Planck systems with local excess chemical potentials: Competition between cations. {\em Math. Biosci. Eng.} {\bf 17} (2020), 3736-3766.

\bibitem{BJLLZ} P. W. Bates, Y. Jia, G. Lin, H. Lu and M. Zhang, Individual flux study via steady-state Poisson-Nernst-Planck systems: Effects from boundary conditions. {\em SIAM J. Appl. Dyn. Syst.,} {\bf16}(1) (2017), 410-430.

\bibitem{BWZ} P. W. Bates, Z. Wen and M. Zhang, Small permanent charge effects on individual fluxes via Poisson-Nernst-Planck models with multiple cations. {\em J. Nonlinear Sci.} (2021), 31-55.

\bibitem{CE} D. P. Chen and R. S. Eisenberg, Charges, currents and potentials in ionic channels of one conformation. {\em Biophys. J.} {\bf 64} (1993), 1405-1421.

\bibitem{CWZZ} J. Chen, Y. Wang, L. Zhang and M. Zhang, Mathematical analysis of Poisson-Nernst-Planck models with permanent charges and boundary layers: Studies on individual fluxes. {\em Nonlinearity.} {\bf 34} (2021), 3879-3906.

\bibitem{CZ22} J. Chen and M. Zhang, Geometric singular perturbation approach to Poisson-Nernst-Planck systems with local hardsphere potential: Studies on zero-current ionic flows with boundary layers. {\em Qual. Theory Dyn. Syst.} {\bf 21} (2022), 139.

\bibitem{DWZ}J. Ding, C. Wang and S. Zhou, Optimal rate convergence analysis of a second order numerical scheme for the Poisson-Nernst-Planck system.  {\em Numer. Math.-Theory, ME,} {\bf 12}, (2019), 607-626. 


\bibitem{E}R. S. Eisenberg, From Structure to Function in Open Ionic Channels. {\em J. Memb. Biol.} {\bf 171} (1999), 1-24.

\bibitem {E03} B. Eisenberg, Proteins, Channels, and Crowded Ions. {\em Biophys. Chem.} {\bf 100} (2003), 507-517.

\bibitem{Eis11} B. Eisenberg, Crowded Charges in Ion Channels. {\em Advances in Chemical Physics,} {\bf148} (2011), 77-223.

\bibitem {EL} B. Eisenberg and W. Liu, Poisson-Nernst-Planck systems for ion channels with permanent charges. {\em SIAM J. Math. Anal.} {\bf 38} (2007), 1932-1966.

\bibitem{EL-17} B. Eisenberg and W. Liu, Relative dielectric constants and selectivity ratios in open ionic channels. {\em Mol. Based Math. Biol.,} {\bf 5} (2017), 125-137.

\bibitem {ELX14} B. Eisenberg,  W. Liu and H. Xu, Reversal  charge and reversal potential:   case studies via classical Poisson-Nernst-Planck models.
{\em Nonlinearity,} {\bf 28} (2015), 103-128.


\bibitem {GE02} D. Gillespie  and R. S. Eisenberg, Physical descriptions of experimental selectivity measurements in ion channels. {\em European Biophys. J.} {\bf 31} (2002),  454-466.



\bibitem {Hen} L. J. Henderson, {\em The Fitness of the Environment: an Inquiry Into the Biological Significance of the Properties of Matter.} Macmillan, New York, 1927.



\bibitem{HFEL12} Y. Hyon, J. Fonseca, B. Eisenberg and C. Liu, Energy variational approach to study charge inversion (layering) near  charged walls. {\em Discrete  Contin. Dyn. Syst. Ser. B,} {\bf 17} (2012), 2725-2743.

\bibitem{HLE} Y. Hyon, C. Liu and B. Eisenberg, PNP equations with steric effects: a model of ion flow through channels. {\em J. Phys. Chem. B.} {\bf 116} (2012), 11422-11441.


\bibitem{JEL} S. Ji, B. Eisenberg and W. Liu, Flux ratios and channel structures. {\em J. Dyn. Diff. Equat.,} {\bf 31} (2019), 1141-1183.

\bibitem{JL} S. Ji and W. Liu, Poisson-Nernst-Planck systems for ion flow with density functional theory for hard-sphere potential: I-V relations and critical potentials. Part I: Analysis. {\em J. Dyn. Diff. Equat.} {\bf 24} (2012), 955-983.

\bibitem{JLZ15} S. Ji, W. Liu and M. Zhang, Effects of (small) permanent charges and channel geometry on ionic flows via classical Poisson-Nernst-Planck models. {\em SIAM. J.  Appl. Math.} {\bf 75} 2015, 114-135.


\bibitem{LLYZ} G. Lin, W. Liu, Y. Yi and M. Zhang: Possion-Nernst-Planck systems for ion flow with density functional theory for local hard-sphere potential. {\em SIAM J. Appl. Dyn. Syst.} {\bf 12} (2013), 1613-1648.

\bibitem {Liu05} W. Liu, Geometric singular perturbation approach to steady-state Poisson-Nernst-Planck systems. {\em SIAM J. Appl. Math.,} {\bf 65} (2005),   754-766.

\bibitem {Liu09} W. Liu, One-dimensional steady-state Poisson-Nernst-Planck systems for ion channels with multiple ion species.
{\em  J. Differ. Equat.,} {\bf 246} (2009),   428-451.

\bibitem{LL}X. Li and B. Lu, Incorporating born solvation energy into the three-dimensional Poisson-Nernst-Planck model to study ion selectivity in KcsAK$^+$ channels. {\em Phy. Rev. E,} {\bf 96} (2017), 062416.

\bibitem{LWWYZ21}C. Liu, C. Wang, S. Wise, X. Yue and S. Zhou, A positivity-preserving, energy stable and convergent numerical scheme for the Poisson-Nernst-Planck system.  {\em Math.  Comput.}, {\bf 90} (2021), 2071-2106.


\bibitem{LWWYZ} C. Liu, C. Wang, S. Wise, X. Yue and S. Zhou, A second order accurate, positivity preserving numerical method for the Poisson-Nernst-Planck system and its convergence analysis.  {\em J. Sci. Comput.} {\bf 97} (2023), 23.

\bibitem {LW} W. Liu and B. Wang, Poisson-Nernst-Planck systems for narrow tubular-like membrane channels. {\em J. Dyn. Diff. Equat.} {\bf 22} (2010), 413-437.

\bibitem{LX14} W. Liu and H. Xu, A complete analysis of  a classical Poisson-Nernst-Planck model for ionic flow.
{\em  J. Differ. Equations,} {\bf 258} (2015), 1192-1228.

\bibitem{ML20} H. Mofidi and W. Liu, Reversal potential and reversal permanent charge with unequal diffusion coefficients via classical Poisson--Nernst--Planck models.
{\em  SIAM J. Appl. Math.,} {\bf 80} (2020), 1908--1935.




\bibitem {NE} W. Nonner and R. S. Eisenberg, Ion permeation and glutamate residues linked by Poisson-Nernst-Planck theory in L-type Calcium channels. {\em Biophys. J.} {\bf 75} (1998), 1287-1305.



\bibitem{NR} S.Y. Noskov and B. Roux, Ion selectivity in potassium channels. {\em Biophys. Chem.} {\bf 124} (2006), 279-291.



\bibitem {PJ} J.-K. Park  and J. W. Jerome, Qualitative properties of steady-state Poisson-Nernst-Planck systems: Mathematical study.
{\em SIAM J. Appl. Math.,} {\bf 57} (1997),   609-630.

\bibitem{RABI} B. Roux, T. W. Allen, S. Berneche and W. Im, Theoretical and computational models of biological ion channels. {\em Quat. Rev. Biophys.}  {\bf 37} (2004), 15-103.


\bibitem {SN} A. Singer and J.  Norbury, A Poisson-Nernst-Planck model for biological ion channels--an asymptotic analysis in a three-dimensional narrow funnel. {\em SIAM J. Appl. Math.,} {\bf 70} (2009),     949-968.


\bibitem{WHWH} X.-S. Wang, D. He, J. Wylie, and H. Huang, Singular perturbation solutions of steady-state Poisson-Nernst-Planck systems.
 {\em Phys. Rev. E,} {\bf 89} (2014), 022722 (1-14).

\bibitem{WBZ} Z. Wen, P. W. Bates, and M. Zhang, Effects on I-V relations from small permanent charge and channel geometry via classical Poisson-Nernst-Planck equations with multiple cations. {\em Nonlinearity,} {\bf 34} (2021), 4464-4502.



\bibitem{ZL}L. Zhang and W. Liu, Effects of large permanent charges on ionic flows via Poisson-Nernst-Planck models.
 {\em  SIAM J. Appl. Dyn. Syst.,} {\bf 19} (2020), 1993--2029.

\bibitem{ZGLL} Q. Zhang, S. Gui, H. Li and B. Lu, Model reduction-based initialization methods for solving the Poisson-Nernst-Planck equations in three-dimensional ion channel simulations. {\em J. Comput. Phy.} {\bf 419} (2020), 109627.











\end{thebibliography}

\end{document}